\documentclass[footnoteAtEnd]{style/nseJournal}

\hypersetup{bookmarksnumbered=true, bookmarksopen=true, bookmarksdepth=2}

\usepackage{placeins}
\usepackage{booktabs}
\usepackage{multirow}
\usepackage{mathtools}
\usepackage{bm}
\usepackage{amssymb}
\usepackage{esint}
\usepackage{xfrac}

\newcommand{\hvec}[1]{\vec{#1}}           
\newcommand{\mathbit}[1]{\bm{#1}}          
\def\oiiint{\mathop{\int\!\!\!\!\int\!\!\!\!\int}\limits}

\newcounter{algorithm}
\renewcommand{\thealgorithm}{\arabic{algorithm}}

\begin{document}

\title{Equivalent Low-order Nonlinear Elimination Newton-Krylov Method for Solving Multi-physics Multi-scale Coupling Problem in HTGR}

\addAuthor{Lixun Liu}{a}
\addAuthor{\correspondingAuthor{Han Zhang}}{a}
\addAuthor{Yingjie Wu}{a}
\addAuthor{Jiong Guo}{a}
\addAuthor{Fu Li}{a}

\correspondingEmail{han-zhang@mail.tsinghua.edu.cn}

\addAffiliation{a}{Institute of Nuclear and New Energy Technology (INET), \\ Key Laboratory of Advanced Reactor Engineering and Safety, \\ Ministry of Education, Tsinghua University, Beijing, 100084, China}

\addKeyword{High-temperature gas-cooled reactor}
\addKeyword{Multi-batch pebbles}
\addKeyword{Multiphysics coupling}
\addKeyword{Newton--Krylov method}
\addKeyword{Nonlinear elimination}
\addKeyword{Equivalent low-order operator}

\titlePage

\begin{abstract}
Fully-implicit Newton--Krylov methods offer robust convergence for tightly-coupled high-temperature gas-cooled reactor (HTGR) multiphysics simulations. However, integrating extensive multi-batch pebble localized variables into the global Newton vector causes massive dimension inflation. Although standard nonlinear elimination (NLE) reduces this dimensionality, the conventional NLE framework incurs prohibitive computational costs due to expensive nested iterations during function evaluations. Alternatively, implementing nonlinear elimination only during Newton steps mitigates this computational overhead, but at the expense of degraded nonlinear convergence. To reconcile this efficiency-convergence dilemma, this study develops a novel equivalent low-order nonlinear elimination (NLE-EL) framework for both steady-state and transient HTGR analysis. By substituting expensive multi-batch pebble temperature evaluations with a homogenized low-order surrogate, the proposed methodology eliminates nested iterations during Jacobian evaluations while maintaining tight coupling consistency. The proposed NLE-EL scheme was implemented in the TAIHANG JSNK framework. Numerical verifications show that the proposed JSNK-NLE-EL scheme achieves a 55 to 123 times speed-up compared to the standard JSNK-NLE scheme, while outperforming the JSNK-NLE-OS scheme by factors ranging from 1.5 to 3.0. Furthermore, cross-code validation against TINTE for a reactivity insertion transient shows excellent agreement, with a maximum peak fuel temperature difference less than 0.01\,$^\circ$C and a 3.78$\times$ speed-up in wall-clock time. These findings demonstrate the exceptional accuracy, efficiency, and practical engineering viability of the proposed framework.
\end{abstract}

\section{Introduction}
\label{sec:introduction}

High-temperature gas-cooled reactors (HTGRs) have garnered global attention as a leading candidate for generation-IV nuclear energy systems due to their inherent safety features, high thermal efficiency, and potential for high-temperature process heat applications. Among various HTGR designs, the pebble-bed HTGR~\cite{Koster2003,ZhongWu2002,Zhang2009} utilizes a core packed with hundreds of thousands of spherical fuel elements, which introduces highly complex thermal-hydraulics and neutronics behaviors. To precisely evaluate reactor safety margins and predict transient behaviors during design-basis accidents, a high-fidelity and tightly coupled multiphysics simulation has become indispensable in modern reactor engineering.

However, the simulations of pebble-bed HTGRs present formidable computational challenges. In the core of pebble-bed HTGRs, the neutron flux and helium coolant thermal-hydraulic fields exhibit profound interdependencies, resulting in a complex multiphysics coupling system. Furthermore, pebble-bed HTGRs utilize graphite fuel elements, and an online refueling scheme~\cite{Kugeler2018} mixes fuel pebbles of various burnups together. These pebbles are thermally coupled through nonlinear radiative heat exchange. Consequently, this combination creates a highly complex, multiphysics, and multiscale nonlinear coupled system.

To solve this tightly-coupled system, the fully-implicit Newton--Krylov (NK)~\cite{Kelley2003,Knoll2004} methods have advanced rapidly and have become a powerful tool for simultaneous multiphysics coupling. The NK method can solve the entire system of nonlinear equations monolithically, updating all variables simultaneously while preserving a robust local second-order convergence rate. Common variants within the NK family include the Jacobian-free Newton--Krylov (JFNK) method~\cite{Knoll2004}, the finite difference-based Jacobian Newton--Krylov (DJNK) method~\cite{Liu2020,Liu2022DJNK}, and the Jacobian-Split Newton--Krylov (JSNK) method~\cite{Liu2024,LiuJSNKnodate}. These NK variants have been widely used to solve multiphysics coupling problems in nuclear reactors~\cite{He2020,Hu2017,Liu2022thesis,LixunLiu2022,Liu2023,LiuJSNKnodate,Tang2025,Wu2022,Zhang2019}.

A practical bottleneck arises, however, from the monolithic nature of the fully-coupled NK framework: macroscopic (global) and microscopic (local) variables are assembled indiscriminately into a single solution vector, causing the total dimension to explode. Consider the multi-batch pebble thermal problem. Assume the reactor core contains $M$ macroscopic mesh cells, each hosting 15 batches of fuel pebbles. If each pebble is discretized into 10 radial layers and each layer tracks an average graphite matrix temperature and a representative TRISO fuel particle temperature, the system accumulates $M \times 15 \times 10 \times 2 = 300M$ localized temperature variables — a 300-fold inflation relative to the macroscopic fields alone. Assembling such a vast number of local variables into the global Newton vector renders the standard fully-coupled approach impractically slow for engineering-scale problems.

To alleviate this issue, the Nonlinear Elimination (NLE)~\cite{Cai2011,Gong2019,LuluLiu2022,Wu2022,Zhang2018} technique has emerged as an alternative. The core feature of NLE lies in pre-solving a subset of highly localized or stiff variables through independent local equations, thereby reducing the original high-dimensional system to a much smaller equivalent system containing only global variables. The standard NLE algorithm provides a mathematically exact implementation of this concept. It features synchronous variable updates and strictly maintains the local quadratic convergence of the global Newton method. Originally developed as a general nonlinear preconditioner by Cai and Li~\cite{Cai2011}, NLE was first applied to pebble-bed reactor multiphysics within the JFNK framework by Park et al.~\cite{Park2010}. In the HTGR context, Zhang et al.~\cite{Zhang2018} introduced a rigorous NLE formulation, and Wu et al.~\cite{Wu2022} later extended this to a multi-level elimination (MLE) scheme that simultaneously handles three spatial scales (macro, meso, and micro).

Nevertheless, the computational cost of the standard NLE approach remains prohibitively high. Because the multi-batch pebbles are thermally coupled to each other through complex, nonlinear inter-batch radiative heat exchange, the pebble and fuel kernel temperature calculations involve expensive nested iterations. Under the NLE method, these nested local iterations must be executed at \textit{every single} residual evaluation. This algorithmic requirement leads to a massive computational overhead, severely undermining the overall efficiency of the NLE method.

To overcome the massive computational overhead inherent in the standard NLE approach, a common industry practice is to apply nonlinear elimination during the function evaluation at the inception of each Newton iteration~\cite{Liu2022thesis}, while freezing the elimination-related variables during the computationally heavy Jacobian evaluations. This treatment is structurally analogous to an Operator-Splitting (OS) scheme, and is thus termed the Operator-Splitting nonlinear elimination (NLE-OS) scheme. By bypassing the elimination process during Jacobian updates, the NLE-OS scheme significantly reduces the runtime per iteration. However, this decoupling comes with severe drawbacks: it introduces lagged-updating errors and destroys the tight Jacobian consistency required by the exact Newton method. Consequently, when performing steady-state calculations or transient simulations with large time steps, the NLE-OS scheme suffers from a severely degraded convergence rate, numerical stalling, or even catastrophic divergence.

To resolve the conflict between computational efficiency and numerical convergence, this study proposes a novel Equivalent Low-order Non-linear Elimination (NLE-EL) framework for multiphysics multi-batch pebbles analysis in pebble-bed HTGR. The core philosophy of the NLE-EL methodology is to substitute the expensive multi-batch pebble temperature evaluations within the Jacobian evaluations with a homogenized low-order surrogate. This equivalent formulation eliminates the computational burden associated with Jacobian evaluations, fully maintaining the tight multiphysics coupling consistency. As a result, the NLE-EL framework converges to the same fixed point as the standard NLE reference, with iteration counts comparable to those of the rigorous NLE scheme, while drastically reducing the global computational overhead.

The remainder of this paper is organized as follows: Section~\ref{sec:physical} details the mathematical formulations and coupling schemes of the neutronics, thermal-hydraulics, and multi-batch pebble thermal models for the pebble-bed HTGR. Section~\ref{sec:numerical} delineates the numerical methods and algorithmic frameworks, including the standard NLE scheme, the NLE-OS scheme, and the proposed NLE-EL scheme. Section~\ref{sec:results} presents the numerical results, comprising steady-state and transient validations for both equivalence and efficiency, as well as cross-code benchmarking against TINTE. Finally, Section~\ref{sec:conclusion} concludes this work and outlines prospects for future research.

\section{Physical Model in HTGR}
\label{sec:physical}

\subsection{Neutronic Model}
\label{sec:neutronic}

\subsubsection{Neutron Diffusion Equation}
\label{sec:diffusion}

The multi-group neutronic diffusion equation is given in Eq.~(\ref{eqn:diffusion1}):
\begin{equation}
\frac{1}{v_g}\frac{\partial\phi_g}{\partial t}=\nabla\cdot D_g\hvec{\nabla}\phi_g-\Sigma_{r,g}\phi_g+\sum_{g^\prime=1}^{G}{\Sigma_{s,g^\prime\rightarrow g}\phi_{g^\prime}}+\frac{(1-\beta)k_t}{k_{\mathrm{eff}}}\chi_g\sum_{g^\prime=1}^{G}{\nu\Sigma_{f,g^\prime}\phi_{g^\prime}}+\chi_g\sum_{i=1}^{6}{\lambda_iC_i}
\label{eqn:diffusion1}
\end{equation}

The delayed neutron precursor concentrations are governed by:
\begin{equation}
\frac{\partial C_i(t)}{\partial t}=\frac{\beta_i k_t}{k_{\mathrm{eff}}}\sum_{g^\prime=1}^{G}(\nu\Sigma_{f,g^\prime}\phi_{g^\prime})-\lambda_iC_i(t),\ \ i=1,2,\ \cdots,6
\label{eqn:precursor}
\end{equation}
where the subscripts $g$ and $g^\prime$ denote neutron group indices, $i$ denotes the delayed precursor group index, and $G$ is the total number of neutron groups. $\phi_g$ is the multi-group scalar neutron flux, $\mathrm{m}^{-2}{\cdot}\mathrm{s}^{-1}$; $v_g$ is the neutron velocity of the $g$-th group, $\mathrm{m}{\cdot}\mathrm{s}^{-1}$; $D_g$ is the diffusion coefficient, $\mathrm{m}$; $\Sigma_{r,g}$ and $\Sigma_{s,g^\prime\rightarrow g}$ are the removal and scattering macroscopic cross-sections, $\mathrm{m}^{-1}$; $\nu$ is the average number of neutrons emitted per fission; $\nu\Sigma_{f,g}$ is the fission production macroscopic cross-section, $\mathrm{m}^{-1}$; $\chi_g$ is the fission spectrum of the $g$-th group; and $k_{\mathrm{eff}}$ is the effective multiplication factor; $k_t$ is a dimensionless time-dependent factor applied to the fission source, defined in the power-constraint discussion below. For the delayed neutron precursors: $\beta_i$, $\lambda_i$, and $C_i$ denote the fraction, decay constant ($\mathrm{s}^{-1}$), and concentration ($\mathrm{m}^{-3}$) of the $i$-th precursor group, respectively; $\beta = \sum_i \beta_i$ is the total delayed neutron fraction.

For the steady-state calculation, the neutronic diffusion equation can be expressed as:
\begin{equation}
\nabla\cdot D_g\hvec{\nabla}\phi_g-\mathrm{\Sigma}_{r,g}\phi_g+\sum_{g^\prime=1(g^\prime\neq g)}^{G}(\mathrm{\Sigma}_{s,g^\prime\rightarrow g}\phi_{g^\prime})+\frac{\chi_g}{k_{\mathrm{eff}}}\sum_{g^\prime=1}^{G}(\nu\mathrm{\Sigma}_{f,g^\prime}\phi_{g^\prime})=0
\label{eqn:diffusion_steady}
\end{equation}

To close the eigenvalue problem for $k_{\mathrm{eff}}$, a total nuclear power constraint is imposed:
\begin{equation}
\oiiint{q_{\mathrm{fis}}dV}-P_{\mathrm{target}}(t)=0
\label{eqn:fission_power}
\end{equation}
where $P_{\mathrm{target}}(t)$ is the prescribed total nuclear power of the reactor~(W), and $q_{\mathrm{fis}}=q_{\mathrm{fis,local}}+q_{\mathrm{fis,nonlocal}}$ is the volumetric total nuclear heat density in each mesh cell~($\mathrm{W}{\cdot}\mathrm{m}^{-3}$), consisting of the local fission heat $q_{\mathrm{fis,local}}$ and the nonlocal heating $q_{\mathrm{fis,nonlocal}}$ from moderation, $(n,\gamma)$, and $\gamma$ heating. Thus $Q_{\mathrm{nuc}}=\oiiint q_{\mathrm{fis}}\,\mathrm{d}V$ is the total nuclear power, and Eq.~(\ref{eqn:fission_power}) enforces $Q_{\mathrm{nuc}}=P_{\mathrm{target}}(t)$. In the steady-state calculation, $k_{\mathrm{eff}}$ is obtained from the eigenvalue problem with $k_t=1$ and the power constraint Eq.~(\ref{eqn:fission_power}). During transients, $k_{\mathrm{eff}}$ is held fixed at this steady-state value: when the total power is prescribed, $k_t$ is solved together with Eq.~(\ref{eqn:fission_power}); otherwise, $k_t$ is prescribed ($k_t=1$ unless a reactivity insertion is applied) and the total power evolves freely.

\subsubsection{Cross-Section Feedback}
\label{sec:cross_section}

The neutronics model captures the temperature dependence of neutron cross-sections via the Doppler effect. The cross-sections are expressed as polynomial functions of the fuel temperature $T_{\mathrm{fue}}$ and the moderator temperature $T_{\mathrm{mod}}$, as given in Eq.~(\ref{eqn:cross_section}).
\begin{equation}
\begin{aligned}
\Sigma=\Sigma_0
&+\Bigl[a_1(T_{\mathrm{fue}}-T_{\mathrm{fue},0})+a_2(T_{\mathrm{fue}}-T_{\mathrm{fue},0})^2+\cdots+a_n(T_{\mathrm{fue}}-T_{\mathrm{fue},0})^n\Bigr]\\
&+\Bigl[b_1(T_{\mathrm{mod}}-T_{\mathrm{mod},0})+b_2(T_{\mathrm{mod}}-T_{\mathrm{mod},0})^2+\cdots+b_n(T_{\mathrm{mod}}-T_{\mathrm{mod},0})^n\Bigr]
\end{aligned}
\label{eqn:cross_section}
\end{equation}
where the parameters $a_i$ and $b_i$ are the polynomial coefficients. $T_{\mathrm{fue},0}$ and $T_{\mathrm{mod},0}$ are the reference fuel temperature and the reference graphite moderator temperature, respectively. $\Sigma_0$ is the basic cross-sectional value under these reference values. These parameters are determined by the VSOP (Very Superior Old Programs) code~\cite{Rutten2005}, a physics calculation program for pebble-bed HTGRs, and are treated as known input data in the present model. The definition of fuel temperature $T_{\mathrm{fue}}$ and moderator temperature $T_{\mathrm{mod}}$ will be given in Section~\ref{sec:pebble_model}.

\subsection{Thermal-Hydraulic Model in Pebble-Bed Porous Media}
\label{sec:thermal_hydraulic}

The thermal-hydraulic behavior within the pebble bed is characterized using a porous media approach based on volume-averaged homogenized parameters. This module concurrently resolves the solid and coolant (helium) temperature distributions, the flow velocity, and the pressure fields. The governing conservation equations for these fields are presented below.

\subsubsection{Solid Temperature Conservation Equation}
\label{sec:solid_temp}

The energy conservation for the solid phase in the porous pebble bed is governed by:
\begin{equation}
\frac{\partial}{\partial t}\bigl((1-\varepsilon)\rho_s c_{p,s} T_s \bigr) = \nabla \cdot \bigl( \lambda_s \hvec{\nabla} T_s \bigr) + \alpha_{\mathrm{conv}} (T_g - T_s) + q_{\mathrm{fis}}
\label{eqn:solid_temp}
\end{equation}
where $\varepsilon$ is the porosity of the pebble bed; $T_s$ is the macroscopic solid temperature, $^\circ\mathrm{C}$; $\rho_s$ is the solid density, $\mathrm{kg}{\cdot}\mathrm{m}^{-3}$; $c_{p,s}$ is the solid heat capacity, $\mathrm{J}{\cdot}\mathrm{kg}^{-1}{\cdot}\mathrm{K}^{-1}$; $\lambda_s$ is the effective solid thermal conductivity, $\mathrm{W}{\cdot}\mathrm{m}^{-1}{\cdot}\mathrm{K}^{-1}$; $\alpha_{\mathrm{conv}}$ is the volumetric convective heat transfer coefficient between the solid and the coolant, $\mathrm{W}{\cdot}\mathrm{m}^{-3}{\cdot}\mathrm{K}^{-1}$; $T_g$ is the gas (coolant) temperature, $^\circ\mathrm{C}$; and $q_{\mathrm{fis}}$ is the volumetric total nuclear heat source deposited in the solid (local fission heat plus nonlocal heating), $\mathrm{W}{\cdot}\mathrm{m}^{-3}$. The three terms on the right-hand side describe thermal conduction, convective heat exchange between solid and coolant, and the direct fission heating, respectively.

\subsubsection{Gas Temperature Conservation Equation}
\label{sec:gas_temp}

The energy conservation for the coolant (helium) phase incorporates conduction, convective exchange with the solid, and advective transport by the flow field:
\begin{equation}
\frac{\partial}{\partial t} \bigl( \varepsilon \rho_g c_{p,g} T_g \bigr) = \nabla \cdot \bigl( \lambda_g \hvec{\nabla} T_g \bigr) + \alpha_{\mathrm{conv}} (T_s - T_g) - \nabla \cdot \bigl( \rho_g c_{p,g} T_g \hvec{\mathbit{U}} \bigr)
\label{eqn:gas_temp}
\end{equation}
where $\rho_g$ is the coolant density, $\mathrm{kg}{\cdot}\mathrm{m}^{-3}$; $c_{p,g}$ is the coolant heat capacity, $\mathrm{J}{\cdot}\mathrm{kg}^{-1}{\cdot}\mathrm{K}^{-1}$; $\lambda_g$ is the coolant thermal conductivity, $\mathrm{W}{\cdot}\mathrm{m}^{-1}{\cdot}\mathrm{K}^{-1}$; and $\hvec{\mathbit{U}} = (U, V, W)^{\mathsf{T}}$ is the Darcy (superficial) velocity vector of the coolant, $\mathrm{m}{\cdot}\mathrm{s}^{-1}$, whose components are defined in Eqs.~(\ref{eqn:momentum_U})--(\ref{eqn:momentum_W}). The three terms on the right-hand side represent thermal conduction, convective heat exchange between solid and coolant, and advective enthalpy transport by the coolant flow, respectively.

\subsubsection{Gas Momentum Conservation Equation}
\label{sec:momentum}

The gas momentum conservation in the porous pebble bed is modeled using a Darcy-type formulation. The coolant velocity is proportional to the pressure gradient. In cylindrical coordinates, the three velocity components are given by:
\begin{equation}
U=-\frac{1}{K_{\mathrm{res}}}\frac{\partial p}{\partial r}
\label{eqn:momentum_U}
\end{equation}
\begin{equation}
V=-\frac{1}{K_{\mathrm{res}}}\frac{\partial p}{\partial z}+\frac{1}{K_{\mathrm{res}}}\rho_g g
\label{eqn:momentum_V}
\end{equation}
\begin{equation}
W=-\frac{1}{K_{\mathrm{res}}r}\frac{\partial p}{\partial\theta}
\label{eqn:momentum_W}
\end{equation}
where $r$, $z$, and $\theta$ are the radial, axial, and azimuthal coordinates, respectively; $U$, $V$, and $W$ are the corresponding Darcy (superficial) velocity components, $\mathrm{m}{\cdot}\mathrm{s}^{-1}$; $p$ is the coolant pressure, $\mathrm{Pa}$; $K_{\mathrm{res}}$ is the coolant flow resistance coefficient under the assumption of isotropic flow resistance, $\mathrm{Pa}{\cdot}\mathrm{s}{\cdot}\mathrm{m}^{-2}$, evaluated locally from the Ergun-type correlation given below; $\rho_g$ is the coolant density, $\mathrm{kg}{\cdot}\mathrm{m}^{-3}$; and $\hvec{g}=(0,g,0)$ is the gravitational acceleration vector, $\mathrm{m}{\cdot}\mathrm{s}^{-2}$, with the axial coordinate $z$ taken positive downward from the top of the core. Note that gravity acts only in the axial ($z$) direction.

For the pebble-bed region, the Ergun-type correlation uses the local superficial mass flux $G_{\mathrm{m}}$ ($\mathrm{kg}{\cdot}\mathrm{m}^{-2}{\cdot}\mathrm{s}^{-1}$), the gas dynamic viscosity $\mu$ ($\mathrm{Pa}{\cdot}\mathrm{s}$), the hydraulic diameter $D_h$ ($\mathrm{m}$; the pebble diameter for the pebble bed), and the porosity $\varepsilon$:
\begin{equation}
\mathrm{Re}=\frac{G_{\mathrm{m}} D_h}{\mu},\qquad \mathrm{Re}_m=\frac{\mathrm{Re}}{1-\varepsilon},
\label{eqn:kres_re}
\end{equation}
\begin{equation}
\psi=\frac{320}{\mathrm{Re}_m}+\frac{6}{\mathrm{Re}_m^{0.1}},
\label{eqn:kres_psi}
\end{equation}
\begin{equation}
K_{\mathrm{res}}=\frac{\psi G_{\mathrm{m}}(1-\varepsilon)}{2\varepsilon^3 D_h},
\label{eqn:kres_R}
\end{equation}
where the first term in Eq.~(\ref{eqn:kres_psi}) represents the viscous (laminar) contribution and the second term the inertial (turbulent) contribution.

\subsubsection{Gas Continuity and Pressure Equation}
\label{sec:mass}

The mass conservation of the coolant gas within the porous pebble bed is governed by the continuity equation:
\begin{equation}
\frac{\partial}{\partial t}(\varepsilon\rho_g)=-\nabla\cdot(\rho_g\hvec{\mathbit{U}})+q_{\mathrm{gas}}
\label{eqn:mass_1}
\end{equation}
where $\varepsilon$ is the porosity of the pebble bed; $\rho_g$ is the coolant density, $\mathrm{kg}{\cdot}\mathrm{m}^{-3}$; $\hvec{\mathbit{U}}=(U,V,W)^{\mathsf{T}}$ is the Darcy (superficial) velocity vector defined in Eqs.~(\ref{eqn:momentum_U})--(\ref{eqn:momentum_W}); and $q_{\mathrm{gas}}$ is the mass source term, $\mathrm{kg}{\cdot}\mathrm{m}^{-3}{\cdot}\mathrm{s}^{-1}$.

Substituting the Darcy velocity components [Eqs.~(\ref{eqn:momentum_U})--(\ref{eqn:momentum_W})] into Eq.~(\ref{eqn:mass_1}) yields a Poisson-type equation for the pressure field:
\begin{equation}
\frac{\partial}{\partial t}(\varepsilon\rho_g)=\nabla\cdot\left[\frac{\rho_g}{K_{\mathrm{res}}}\left(\hvec{\nabla}p-\rho_g\hvec{g}\right)\right]+q_{\mathrm{gas}}
\label{eqn:mass_poisson}
\end{equation}

\subsection{Multi-batch Fuel Pebble Model}
\label{sec:pebble_model}

\begin{figure}[t]
  \centering
  \includegraphics[width=140mm]{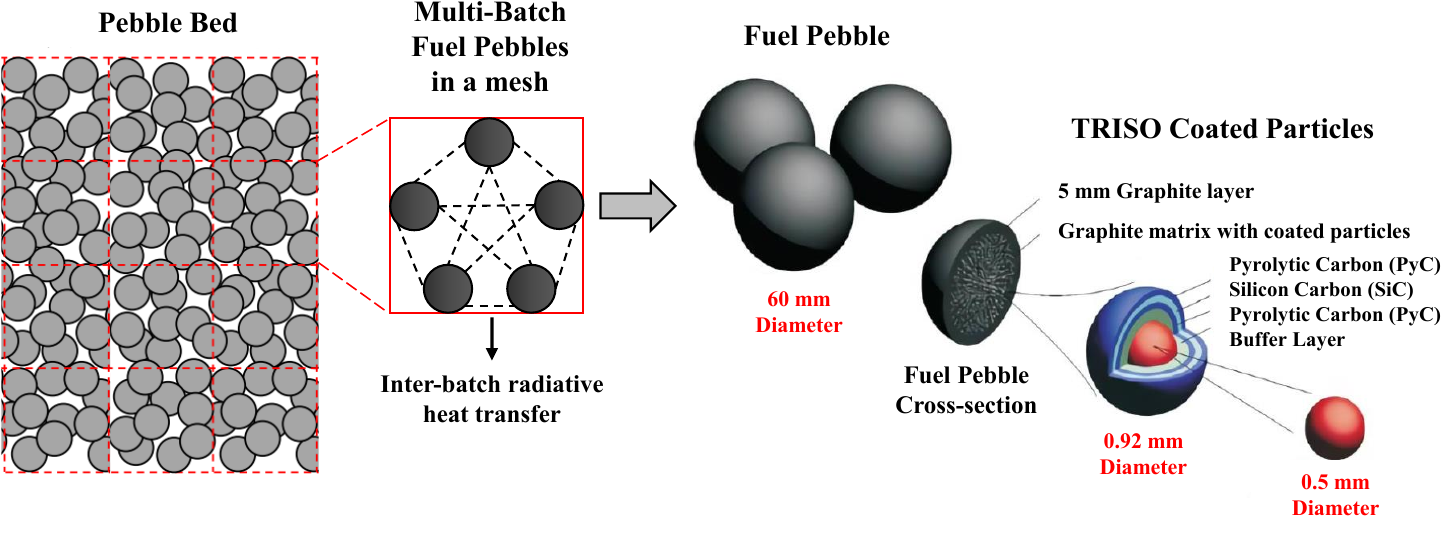}
  \caption{The relationship between pebble bed, multi-batch fuel pebbles, and TRISO coated particles in HTGR.}
  \label{fig:pebble_TRISO}
\end{figure}

The defining characteristic of a pebble-bed HTGR is its core, which consists of a large, randomly packed bed of spherical fuel pebbles. Each fuel pebble is 6~cm in diameter and has a 0.5-cm-thick outer shell of pure graphite. The inner graphite matrix contains over 10,000 randomly distributed TRISO particles, each approximately 1~mm in diameter. As shown in Figure~\ref{fig:pebble_TRISO}, each TRISO particle consists of a UO$_2$ kernel surrounded by four coating layers. Fission heat generated in the kernel is conducted through the coatings to the graphite matrix and ultimately transferred from the pebble surface to the helium coolant by convection.

The HTGR employs a continuous online refueling scheme: fresh fuel pebbles are loaded from the top of the core and traverse the active zone multiple times. Upon discharge from the bottom, pebbles that have not reached their target burnup are recirculated back to the top, while those that have are transferred to spent fuel storage. As a result, a single computational mesh cell can contain pebbles from multiple burnup batches, each characterized by its number of passes through the core. These batches exhibit distinct burnup levels and fission power densities, leading to different surface and internal temperature distributions. Pebbles from different batches exchange thermal energy via radiative heat transfer. This inter-batch radiative coupling forms a fully connected network—a `complete graph' structure—as illustrated in Figure~\ref{fig:pebble_TRISO}.

\subsubsection{Temperature Distribution within Pebbles}
\label{sec:pebble_temp_dist}

The heat transfer of each pebble batch can be described by a one-dimensional heat conduction equation:
\begin{equation}
\frac{\partial}{\partial t}\bigl((\rho c)_{b,k}T_{b,k}\bigr)=\frac{1}{r^2}\frac{d}{dr}\left(\lambda_{b,k}r^2\frac{dT_{b,k}}{dr}\right)+q_{b,k}
\label{eqn:pebble_heat}
\end{equation}
where the subscript $k$ denotes the fuel pebble batch number;
$(\rho c)_{b,k}$ is the product of density and specific heat capacity, $\mathrm{J}{\cdot}\mathrm{m}^{-3}{\cdot}\mathrm{K}^{-1}$;
$T_{b,k}$ is the graphite matrix temperature of the $k$-th batch, $^\circ\mathrm{C}$;
$\lambda_{b,k}$ is the thermal conductivity of the $k$-th batch, which is a nonlinear function of temperature, $\mathrm{W}{\cdot}\mathrm{m}^{-1}{\cdot}\mathrm{K}^{-1}$;
and $q_{b,k}$ is the heat source density of the $k$-th batch, $\mathrm{W}{\cdot}\mathrm{m}^{-3}$. The heat source $q_{b,k}$ depends on the pebble batch but is independent of the fuel layers; i.e., spatial self-shielding within the fuel zone is neglected. This assumption is well justified for the present pebble fuel: the fuel zone is only weakly absorbing at the pebble scale, because the graphite matrix dominates the fuel-zone volume and the TRISO fuel loading is dilute, so the diffusion length $L_{\mathrm{d}}=\sqrt{D/\Sigma_a}$ is large compared with the fuel-zone radius ($\approx2.5$ cm). The resulting intra-pebble spatial flux depression is therefore weak across the burnup range considered, and a radially flat fission source is a good approximation; being flat, it tends to slightly overestimate the peak fuel-kernel temperature and is thus conservative with respect to the fuel-safety limit. The relationship between $q_{b,k}$ and the local and nonlocal components of the macroscopic nuclear heat is as follows:
\begin{equation}
q_{b,k}=\frac{f_k}{p_k}\frac{q_{\mathrm{fis,local}}}{1-\varepsilon}+\frac{q_{\mathrm{fis,nonlocal}}}{1-\varepsilon}
\label{eqn:heat_source}
\end{equation}
where $f_k$ represents the fission power fraction of the $k$-th fuel pebble batch, $p_k$ is the volume fraction of the $k$-th batch, $N$ is the total number of batches, $q_{\mathrm{fis,local}}$ is the local fission heat density, and $q_{\mathrm{fis,nonlocal}}$ is the nonlocal heating density. The local fission heat is distributed among batches according to $f_k/p_k$, while the nonlocal heat is deposited uniformly in all batches. The source is applied only in the fuel zone and vanishes in the graphite shell; in the radial discretization, the layer-wise source factor is normalized so that the volume-integrated heat equals the macroscopic value. The sums of $f_k$ and $p_k$ across all batches within a macroscopic mesh are both equal to 1.0.
\begin{equation}
\sum_{k=1}^{N}f_k=1
\label{eqn:sum_f}
\end{equation}
\begin{equation}
\sum_{k=1}^{N}p_k=1
\label{eqn:sum_p}
\end{equation}
Both $f_k$ and $p_k$ are obtained from the external VSOP~\cite{Rutten2005} code and serve as known input parameters.

The boundary conditions for the fuel pebble temperature equation (Eq.~(\ref{eqn:pebble_heat})) are as follows:

At the pebble center ($r=0$), a Neumann boundary condition is applied:
\begin{equation}
\left.\frac{dT_{b,k}}{dr}\right|_{r=0}=0
\label{eqn:bc_center}
\end{equation}

At the pebble outer surface ($r=R$), a Robin boundary condition is applied:
\begin{equation}
\begin{aligned}
p_k A_{\mathrm{peb}}{\lambda_{b,k}}\frac{dT_{b,k}}{dr}\Big|_{r=R}
&=p_k\sum_{\mathrm{adj}}\lambda_{\mathrm{eff},b}\frac{A_{\mathrm{adj}}}{h_{\mathrm{adj}}}(T_{s,\mathrm{adj}}-T_{b,k}(R))\\
&\quad +p_k\alpha_{\mathrm{conv}}(T_{g}-T_{b,k}(R))\Delta V_{\mathrm{mac}}\\
&\quad +p_k A_{\mathrm{peb}}\frac{\epsilon_k}{\sum_{m=1}^Np_m\epsilon_m}\sum_{m=1}^Np_m\epsilon_m\sigma(T_{b,m}^4(R)-T_{b,k}^4(R))
\end{aligned}
\label{eqn:bc_surface}
\end{equation}

In the boundary condition Eq.~(\ref{eqn:bc_surface}), three heat transfer mechanisms are accounted for: The first term on the right-hand side represents the combined conduction and radiation effects between adjacent macroscopic meshes. The second term represents the convective heat transfer between the fuel pebbles and the helium coolant within the mesh. The third term represents the radiative heat exchange between different fuel batches within the mesh.

where $T_{b,k}(R)$ denotes the surface temperature of the $k$-th fuel pebble batch.
$T_{s,\mathrm{adj}}$ denotes the solid temperature of the adjacent macroscopic meshes.
$\lambda_{\mathrm{eff},b}$ is the effective thermal conductivity of the pebble bed, calculated using the Zehner--Schl\"{u}nder model~\cite{Zehner1970}. This coefficient accounts for both the heat conduction and radiative heat transfer effects of the pebbles and is a nonlinear function of the macroscopic solid temperature.
$\alpha_{\mathrm{conv}}$ is the gas-solid convective heat transfer coefficient for the porous medium in the macroscopic mesh.
$\epsilon_k$ represents the emissivity of the surface of the $k$-th pebble batch, which is a nonlinear function of the pebble surface temperature.
$\sigma$ is the Stefan--Boltzmann constant, with $\sigma = 5.67\times 10^{-8}\,\mathrm{W}{\cdot}\mathrm{m}^{-2}{\cdot}\mathrm{K}^{-4}$.
$\Delta V_{\mathrm{mac}}$ is the volume of the macroscopic mesh;
$A_{\mathrm{peb}}$ is the surface area of all pebbles within a macro mesh. Their relationship is defined by Eq.~(\ref{eqn:area_relation}):
\begin{equation}
\frac{A_{\mathrm{peb}}}{4\pi R^2}=\frac{\Delta V_{\mathrm{mac}}(1-\varepsilon)}{4\pi R^3/3}
\label{eqn:area_relation}
\end{equation}

Assuming that the neutronic parameters ($q_{\mathrm{fis}}$) and thermal-hydraulic parameters ($T_s$, $T_g$, $\alpha_{\mathrm{conv}}$, $\Delta V_{\mathrm{mac}}$) in the macroscopic mesh have been obtained from the neutronic and thermal-hydraulic calculations, the fuel pebble temperature distribution (Eq.~(\ref{eqn:pebble_heat})) can be solved.

After discretization, the equation can be solved using numerical methods such as the Finite Difference Method or the Nodal Method. To achieve high-precision solutions with a coarse mesh, this study employs the nodal method to calculate the temperature distribution within the fuel pebble.

\subsubsection{Macroscopic-Pebble Temperature Equivalence}
\label{sec:macro_pebble_rel}

Integrating the one-dimensional heat conduction equation (Eq.~(\ref{eqn:pebble_heat})) over the whole pebble domain, while performing a batch-weighted summation using volume fractions $p_k$ for all batch pebbles within a macro-grid cell, yields the following equation~(\ref{eqn:integrated_1}):
\begin{equation}
\frac{\partial}{\partial t}\left(\sum_{k=1}^{N}\left(p_k\int_{0}^{R}{(\rho c)_{b,k}T_{b,k}}4\pi r^2dr\right)\right)=\sum_{k=1}^{N}p_k\left(4\pi R^2\lambda_{b,k}\left.\frac{dT_{b,k}}{dr}\right|_{r=R}\right)+\frac{q_{\mathrm{fis}}}{1-\varepsilon}\frac{4\pi}{3}R^3
\label{eqn:integrated_1}
\end{equation}

Then consider the boundary conditions at the pebble surface (Eq.~(\ref{eqn:bc_surface})) and the relationship between macroscopic mesh and single pebble (Eq.~(\ref{eqn:area_relation})), the Eq.~(\ref{eqn:integrated_2}) can be obtained:
\begin{equation}
\begin{aligned}
\frac{\partial}{\partial t} \biggl( \sum_{k=1}^{N} p_k \int_{0}^{R} (\rho c)_{b,k} T_{b,k} 4\pi r^2 \mathrm{d}r \biggr) \frac{(1 - \varepsilon)\Delta V_{\mathrm{mac}}}{4\pi R^3 / 3}
&= \sum_{\mathrm{adj}} \lambda_{\mathrm{eff},b} \frac{A_{\mathrm{adj}}}{h_{\mathrm{adj}}} (T_{s,\mathrm{adj}} - \overline{T_b(R)}) \\
&\quad + \alpha_{\mathrm{conv}} (T_g - \overline{T_b(R)})\Delta V_{\mathrm{mac}} + q_{\mathrm{fis}}\Delta V_{\mathrm{mac}}
\label{eqn:integrated_2}
\end{aligned}
\end{equation}
where $\overline{T_b(R)}$ denotes the average surface temperature of the multi-batch pebbles, defined as Eq.~(\ref{eqn:avg_surface_temp}).
\begin{equation}
\overline{T_b(R)}\triangleq\sum_{k=1}^{N}{p_kT_{b,k}(R)}
\label{eqn:avg_surface_temp}
\end{equation}

It should be noted that the structure of Eq.~(\ref{eqn:integrated_2}) is highly analogous to the macroscopic solid temperature equation (Eq.~(\ref{eqn:solid_temp})). What's more, the average surface temperature of all pebble batches within a mesh must be equivalent to the macroscopic solid temperature. This identity ensures that the total heat flux released from the surfaces of all pebble batches to the helium coolant strictly matches the macroscopic energy transferred between the solid matrix and the coolant field.
\begin{equation}
\overline{T_b(R)}\equiv T_s
\label{eqn:temp_equivalence}
\end{equation}

Evidently, this identity holds inherently under steady-state conditions when the transient term is zero. However, it may not persist during transients, as the transient terms in the respective equations are not necessarily identical.

To preserve this equivalence throughout the whole transient simulation, the time-derivative term in the macroscopic solid temperature equation must be modified by the cumulative heat capacity of the multi-batch pebbles, defined as Eq.~(\ref{eqn:eff_heat_capacity}):
\begin{equation}
(\rho c_p)_{s,\mathrm{eff}}\triangleq\frac{\sum_{k=1}^{N}\left(p_k\int_{0}^{R}(\rho c)_{b,k}4\pi r^2dr\right)}{4\pi R^3/3}
\label{eqn:eff_heat_capacity}
\end{equation}
\begin{equation}
q_{\rho c}\triangleq\frac{\partial}{\partial t}\left(\sum_{k=1}^{N}\left(p_k\int_{0}^{R}{(\rho c)_{b,k}T_{b,k}}4\pi r^2dr\right)\right)\frac{(1-\varepsilon)}{4\pi R^3/3}-\frac{\partial}{\partial t}\bigl((\rho c_p)_{s,\mathrm{eff}}\overline{T_b(R)}(1-\varepsilon)\bigr)
\label{eqn:q_rho_c}
\end{equation}

Based on the above two parameters, the modified governing equation for the macroscopic solid temperature in the pebble bed region is formulated as follows:
\begin{equation}
\frac{\partial}{\partial t} \bigl( (\rho c_p)_{\mathrm{s,eff}} T_s (1 - \varepsilon) \bigr) \Delta V_{\mathrm{mac}} = \sum_{\mathrm{adj}} \lambda_{\mathrm{eff},b} \frac{A_{\mathrm{adj}}}{h_{\mathrm{adj}}} (T_{s,\mathrm{adj}} - T_s) + \alpha_{\mathrm{conv}} (T_g - T_s) \Delta V_{\mathrm{mac}} + (q_{\mathrm{fis}} + q_{\rho c}) \Delta V_{\mathrm{mac}}
\label{eqn:modified_solid}
\end{equation}

The two parameters, $(\rho c_p)_{s,\mathrm{eff}}$ and $q_{\rho c}$, are dynamically updated upon the completion of multi-batch pebbles temperature evaluation to feed back into the macroscopic solid temperature field calculation. Consequently, the converged macroscopic solid temperature remains identical to the ensemble average of the multi-batch fuel pebble surface temperatures, thereby ensuring the mathematical equivalence between the macroscopic solid temperature and pebble temperature.

Additionally, Zhang et al.~\cite{Zhang2026} also proposed an alternative formulation for calculating the effective heat capacity, which likewise aims to establish temperature equivalence. However, the assertion that the TINTE code strictly relies on the thin shell assumption is somewhat inaccurate. On one hand, TINTE does not assume that the average temperature of the outermost thin shell is approximately equal to the pebble surface temperature; instead, it explicitly accounts for the discrepancy between these two temperatures by the internal variable TMFG(3). On the other hand, although TINTE conventionally utilizes the outermost thin shell to establish an equivalence with the macroscopic solid temperature, this mapping can be extended across the entire pebble domain by appropriately adjusting the internal variable BERAND.

Overall, the time-derivative term of the macroscopic solid temperature field is explicitly coupled to the localized multi-batch pebble temperature distribution. Conversely, the boundary conditions for these multi-batch pebbles are governed by the macroscopic thermal-hydraulic fields. This interdependence establishes a tight bidirectional feedback loop, presenting a significant numerical challenge for monolithic convergence.

\subsubsection{TRISO Fuel Kernel Temperature Model}
\label{sec:overheating}

The aforementioned calculation only yields the graphite matrix temperatures for each radial layer within the various fuel pebble batches. To provide accurate temperature-dependent cross-section feedback for neutronic analysis and to ensure that the peak fuel particle temperature remains within safety limits during accidents, it is essential to determine the temperature within the fuel particles. In this study, a computationally efficient coated particle overheating model is adopted, the detailed derivation of which can be found in Ref.~\cite{Gerwin2010}. In the steady state, the fuel kernel temperature is described by the following equation:
\begin{equation}
T_{\mathrm{fue},k}=T_{b,k}+q_{b,k}\Omega
\label{eqn:steady_overheat}
\end{equation}
where the parameter $\Omega$ represents the difference between the average temperature in the coated particle kernel and the matrix graphite, divided by the local power density at equilibrium conditions, unit~$\mathrm{K}{\cdot}\mathrm{m}^3{\cdot}\mathrm{W}^{-1}$.

In the transient state, the temperature variation of the fuel kernel is described by the following equation:
\begin{equation}
(\rho c)_{\mathrm{fue}}\frac{dT_{\mathrm{fue},k}(t)}{dt}=q_{b,k}(t)-\frac{T_{\mathrm{fue},k}(t)-T_{b,k}(t)}{\Omega}
\label{eqn:transient_overheat}
\end{equation}

Assuming that both the heat source $q_{b,k}$ and the average temperature $T_{b,k}$ of each pebble layers vary linearly over time, the governing equation becomes a first-order ordinary differential equation (ODE), which can be solved analytically. For a more sophisticated treatment of the TRISO-coated particle temperature model, one may refer to Ref.~\cite{Wu2022}.

\subsubsection{Representative Fuel Kernel and Moderator Temperature}
\label{sec:representative_temp}

Once the fuel particle and moderator temperatures for each layer within all pebble batches are determined using the above formulas, the volume-weighted averaging can be applied over all pebble batches and radial layers. This yields the representative fuel kernel temperature and the representative moderator temperature for the current macroscopic grid, as formulated below:
\begin{equation}
T_{\mathrm{mod}}=\sum_{k=1}^{N}\left[p_k\frac{\sum_{i}{V_iT_{b,k,i}}}{\sum_{i} V_i}\right]
\label{eqn:rep_mod_temp}
\end{equation}
\begin{equation}
T_{\mathrm{fue}}=\sum_{k=1}^{N}\left[p_k\frac{\sum_{i}{V_iT_{\mathrm{fue},k,i}}}{\sum_{i} V_i}\right]
\label{eqn:rep_fue_temp}
\end{equation}
where $T_{b,k,i}$ and $T_{\mathrm{fue},k,i}$ denote the average matrix temperature and the fuel kernel temperature, respectively, for the $i$-th radial mesh layer of the $k$-th fuel pebble batch. The two resulting representative temperatures ($T_{\mathrm{fue}}$ and $T_{\mathrm{mod}}$) are then utilized in Eq.~(\ref{eqn:cross_section}) to determine the neutron cross-sections.

\subsection{Multiphysics Coupling Structure}
\label{sec:complexity}

In summary, the pebble-bed HTGR core encompasses the neutronic field, the macroscopic thermal-hydraulic (T-H) field (including solid/gas temperature, velocity, and pressure fields), and the multi-batch fuel pebble temperature fields. The following illustrates the coupling relationships among these components, as shown in Figure~\ref{fig:coupling}:

\begin{figure}[t]
  \centering
  \includegraphics[width=140mm]{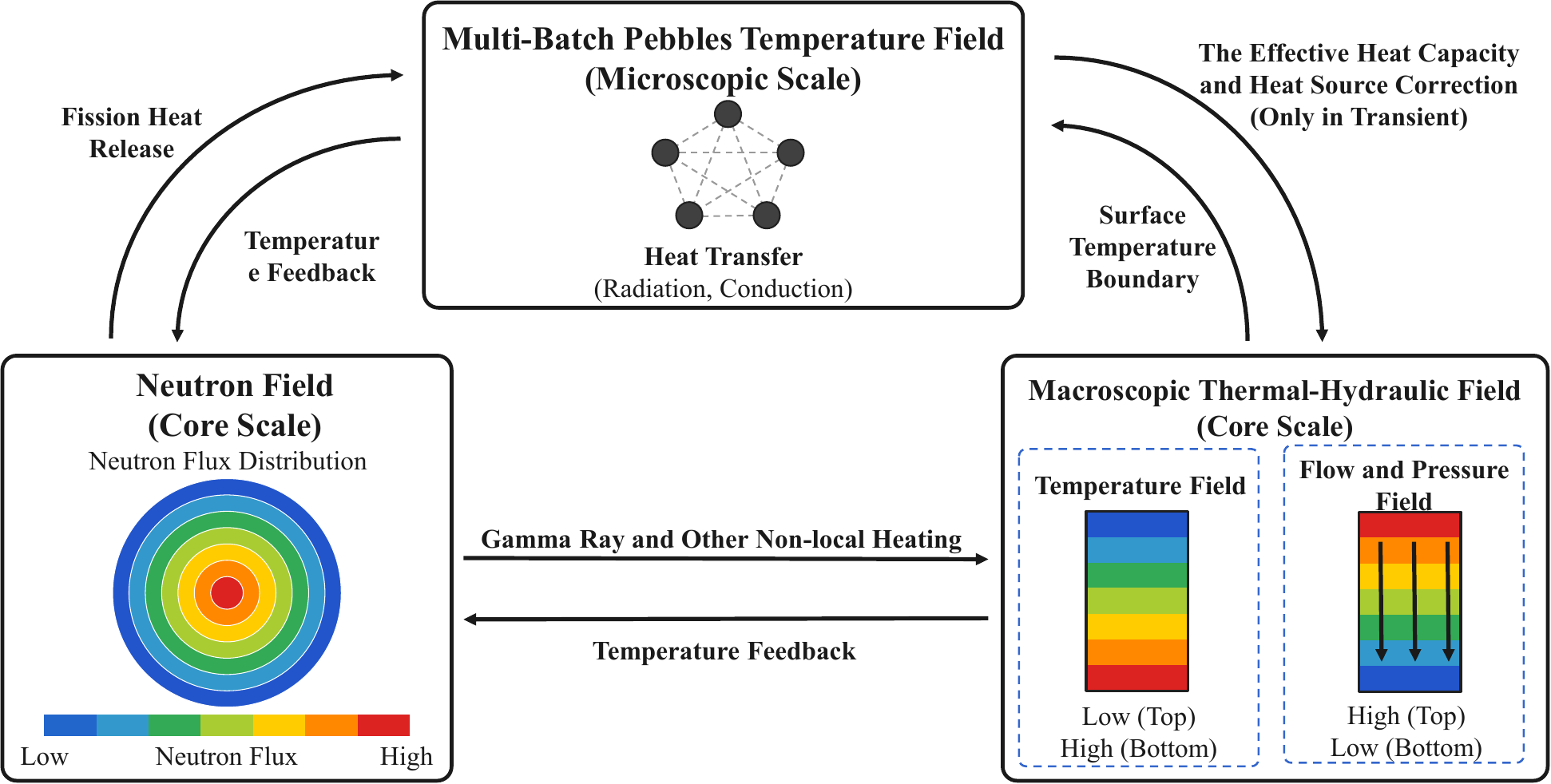}
  \caption{The coupling relationship between neutronics, thermal-hydraulics, and multi-batch pebbles.}
  \label{fig:coupling}
\end{figure}

\textbf{Neutronics and Fuel Pebble Fields:} These two fields are bidirectionally coupled. The fission rate from the neutronic field determines the volumetric heat source within the pebbles, which governs their internal temperature distribution. Conversely, the fuel kernel and moderator temperatures feed back to the neutron cross-sections through the Doppler effect.

\textbf{Fuel Pebbles and Macroscopic T-H Field:} The macroscopic gas and solid temperature fields define the convective and conductive boundary conditions for the pebble heat conduction equation. In turn, the multi-batch pebble temperature solution provides the effective heat capacity $(\rho c_p)_{s,\mathrm{eff}}$ and the source correction $q_{\rho c}$ to the macroscopic solid temperature equation.

\textbf{Neutronics and Macroscopic Temperature Field:} Owing to the long mean free path of fission-induced gamma rays, a fraction of the fission energy is deposited in remote regions beyond the core, including the graphite reflectors and support structures. The resulting temperature field in these regions influences the neutronics through both cross-section feedback and spatial flux redistribution.

\textbf{Inter-batch Coupling:} Fuel pebbles belonging to different burnup batches within the same macroscopic mesh exchange thermal energy via radiative heat transfer at their surfaces, forming a fully-connected inter-batch thermal network.

These physical fields constitute a multiphysics and multiscale nonlinear coupling system, as expressed in Eq.~(\ref{eqn:system}), where $\mathbit{x}_{\mathrm{neut}}$, $\mathbit{x}_{\mathrm{ther}}$, $\mathbit{x}_{\mathrm{peb}}$ denote the solution vectors of the neutronics, thermal-hydraulics, and multi-batch fuel pebble fields, respectively.
\begin{equation}
\mathbit{F}(\mathbit{x})=\left[\begin{matrix}\mathbit{F}_{\mathrm{neut}}\\\mathbit{F}_{\mathrm{ther}}\\\mathbit{F}_{\mathrm{peb}}\end{matrix}\right],\ \ \mathbit{x}=\left[\begin{matrix}\mathbit{x}_{\mathrm{neut}}\\\mathbit{x}_{\mathrm{ther}}\\\mathbit{x}_{\mathrm{peb}}\end{matrix}\right]
\label{eqn:system}
\end{equation}

It should be noted that the number of variables associated with multi-batch fuel pebbles far exceeds those of the macroscopic neutronic and thermal-hydraulic fields. Assuming each macroscopic mesh contains 15 pebble batches and each pebble is discretized into 10 radial layers, and each layer requires the calculation of both an average graphite matrix temperature and a representative fuel particle temperature, a total of 300 local parameters will be introduced within a single macroscopic mesh, which significantly increases the total dimensionality of the system.

\section{Numerical Method}
\label{sec:numerical}

This section focuses on the numerical methods employed to solve the multiphysics and multiscale nonlinear coupling system. The fundamental JSNK method is introduced first. The nonlinear elimination technique, implemented to address the multiscale challenges of fuel pebbles, is then discussed together with the limitations of existing nonlinear elimination approaches. Finally, the newly proposed equivalent low-order nonlinear elimination technique is presented.

\subsection{The JSNK Method}
\label{sec:jsnk_outline}

The Newton-Krylov (NK) method is a widely used numerical method for solving the nonlinear equations $\mathbit{F}(\mathbit{x}) = \mathbit{0}$, where $\mathbit{F}$ is a vector-valued function of nonlinear residuals and $\mathbit{x}$ is the solution vector to be found. At each Newton iteration, Newton's linearization equation (Eq.~(\ref{eqn:newton})) is solved by the Krylov subspace iteration method. The coefficient matrix $\mathbit{J}$ is called the Jacobian matrix, whose elements are the first derivatives of the nonlinear function $\mathbit{F}$.
\begin{equation}
\mathbit{J}(\mathbit{x})\cdot\delta\mathbit{x}=-\mathbit{F}(\mathbit{x})
\label{eqn:newton}
\end{equation}

There are various extensions of the Newton-Krylov (NK) method, such as the JFNK~\cite{Knoll2004}, DJNK~\cite{Liu2020}, and JSNK~\cite{Liu2024} methods. In this work, the JSNK method is adopted. Compared to the traditional JFNK approach, this method enables the automatic construction of more efficient preconditioning matrices, offering superior performance in terms of iteration counts, convergence stability, and overall computational efficiency. The core feature of the JSNK method is to split the residual function and Jacobian matrix into two parts:
\begin{equation}
\mathbit{F}(\mathbit{x})=\mathbit{F}_A(\mathbit{x})+\mathbit{F}_B(\mathbit{x})
\label{eqn:split_F}
\end{equation}
\begin{equation}
\mathbit{J}(\mathbit{x})=\frac{\partial\mathbit{F}(\mathbit{x})}{\partial\mathbit{x}}=\mathbit{J}_A(\mathbit{x})+\mathbit{J}_B(\mathbit{x})
\label{eqn:split_J}
\end{equation}

where the terms $\mathbit{J}_A$ and $\mathbit{J}_B$ are two Jacobian matrices corresponding to two functions $\mathbit{F}_A$ and $\mathbit{F}_B$. The Jacobian $\mathbit{J}_A$, derived from $\mathbit{F}_A$, is a sparse matrix without dense blocks and can be efficiently computed by finite differences with the graph coloring algorithm~\cite{Bozdag2010,Coleman1983,Liu2025}. This matrix serves as an efficient preconditioner for the Krylov subspace iteration method. The remaining part $\mathbit{F}_B$ is not explicitly constructed due to the dense row, and its Jacobian-vector product can be approximated by the finite difference in each Krylov subspace iteration, which is similar to the JFNK method.
\begin{equation}
\mathbit{J}(\mathbit{x})\cdot\mathbit{v}=\mathbit{J}_A(\mathbit{x})\cdot\mathbit{v}+\mathbit{J}_B(\mathbit{x})\cdot\mathbit{v}=\mathbit{J}_A(\mathbit{x})\cdot\mathbit{v}+\frac{\mathbit{F}_B(\mathbit{x}+\epsilon\mathbit{v})-\mathbit{F}_B(\mathbit{x})}{\epsilon}
\label{eqn:jvp}
\end{equation}

The residual functions $\mathbit{F}_B$ that induce dense structures in the Jacobian matrix typically involve summation or integral terms, thereby coupling with a multitude of variables. If those global constraint equations do not exist, $\mathbit{F}_B$ becomes zero, making the JSNK method equivalent to the DJNK method.

In this paper, the multi-batch pebble temperature equations only involve localized grid variables and do not produce dense blocks. Therefore, their governing equations are placed within $\mathbit{F}_A$ and are called during the Jacobian matrix evaluation. Besides the global total nuclear power constraint (Eq.~(\ref{eqn:fission_power})), which produces a dense row in steady state and in transients with a prescribed total power, the nonlocal nuclear heat source in the steady-state macroscopic solid-temperature equations also introduces dense blocks.

\begin{figure}[t]
  \centering
  \includegraphics[width=155mm]{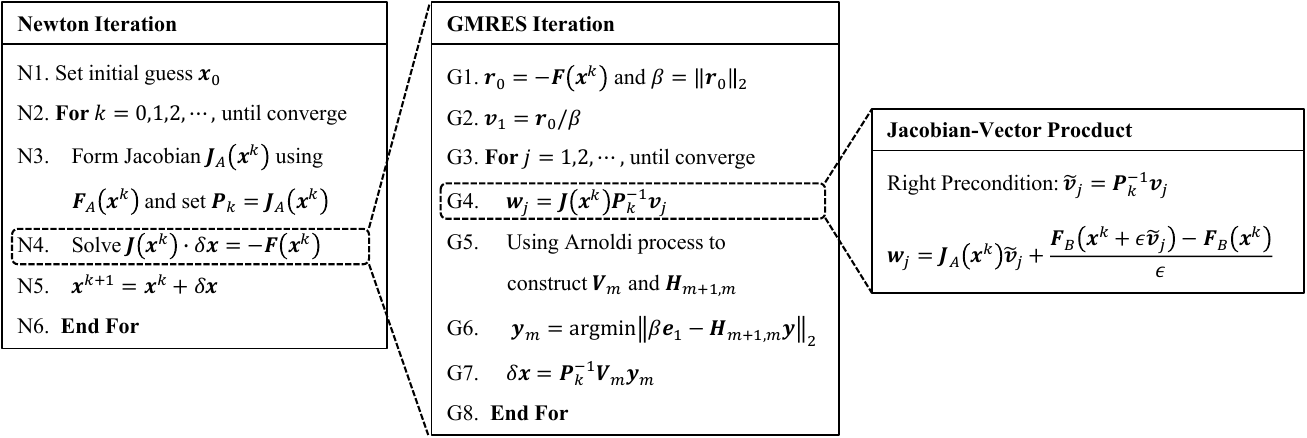}
  \caption{The computational workflow of the JSNK method.}
  \label{fig:jsnk_workflow}
\end{figure}

The computational workflow of the JSNK method is illustrated in Figure~\ref{fig:jsnk_workflow}, which consists of a nested iterative structure. The outer loop performs the Newton iteration, while the inner loop executes the Krylov subspace iteration. The Jacobian-vector product of the JSNK method in each Krylov iteration can be evaluated as following Eq.~(\ref{eqn:jvp}), where the term $\epsilon$ represents a small perturbation.

However, if all variables --- including macroscopic global variables ($\mathbit{x}_{\mathrm{neut}},\mathbit{x}_{\mathrm{ther}}$) and microscopic local variables ($\mathbit{x}_{\mathrm{peb}}$) --- are integrated into a single solution vector, the total dimension of the governing equations will suffer from catastrophic inflation. Taking the aforementioned multi-batch pebbles problem as an example: assume the core contains $M$ macroscopic cells, with each cell containing 15 batches of fuel pebbles. If each pebble is divided into 10 radial layers, and each layer requires the calculation of both an average graphite matrix temperature and a representative fuel particle temperature, the system would encompass $300M$ local temperature variables. This is 300 times the number of macroscopic solid temperature variables, leading to a drastic increase in the dimensionality of the solution vector. Such an approach is both computationally inefficient and unnecessary.

\subsection{Traditional Nonlinear Elimination Techniques}
\label{sec:traditional_nle}

Nonlinear Elimination (NLE) is a nonlinear preconditioning technique that isolates and pre-solves localized stiff components within an implicit framework. By removing a vast number of local variables and eliminating severe nonlinear imbalances before the global linear iteration, it preserves the robust quadratic convergence rate of Newton--Krylov methods for multiphysics multiscale problems. In this section, the elimination procedure for multi-batch fuel pebble temperatures is first detailed; subsequently, several widely used NLE schemes within the Newton--Krylov framework are introduced.

\subsubsection{Elimination of Multi-batch Fuel Pebble Temperature}
\label{sec:elimination_pebble}

Once the macroscopic neutronic parameters (e.g., fission heat source density) and thermal-hydraulic parameters (e.g., solid/gas temperatures and convective heat transfer coefficients) are determined, the temperature distribution of the multi-batch fuel pebbles can be calculated following Algorithm~\ref{alg:pebble_temp}. The solution process involves two nested iteration loops:

\textbf{Inner Iteration:} This loop addresses the temperature-dependency of material properties (thermal conductivity, density, and heat capacity) within each pebble radial layer. Iterations continue until the temperature of each layer achieves convergence.

\textbf{Outer Iteration:} This loop handles the coupling effect induced by radiative heat transfer between the outer surfaces of different pebble batches. The loop terminates when the net radiative heat exchange summed over all pebble batches falls below a prescribed tolerance.

In essence, the inner iteration is driven by the temperature--property coupling, while the outer iteration is driven by the inter-batch radiative coupling. To simplify the following discussion, the computational procedure is encapsulated by the functional mapping:
\begin{equation}
\mathbit{x}_{\mathrm{peb}}=\mathbit{g}(\mathbit{x}_{\mathrm{neut}},\mathbit{x}_{\mathrm{ther}})
\label{eqn:pebble_mapping}
\end{equation}

\medskip
\noindent\refstepcounter{algorithm}\label{alg:pebble_temp}
\textbf{Algorithm \thealgorithm: Multi-batch Pebble Temperature Solution within a Macroscopic Mesh}

\nopagebreak\smallskip
\noindent\begin{tabular}{@{} r p{0.88\textwidth} @{}}
\toprule
\multicolumn{2}{@{} p{\textwidth} @{}}{\textbf{Input:} The neutronic parameters ($q_{\mathrm{fis}}$) and thermal-hydraulic parameters ($T_s$, $T_g$, $\alpha_{\mathrm{conv}}$).} \\
\multicolumn{2}{@{} p{\textwidth} @{}}{\textbf{Output:} The representative fuel kernel temperature ($T_{\mathrm{fue}}$) and moderator temperature ($T_{\mathrm{mod}}$); the effective heat capacity ($(\rho c_p)_{\mathrm{s,eff}}$) and the heat capacity correction term ($q_{\rho c}$) for the macroscopic solid temperature field.} \\
\midrule
1. & Do: \hfill \# Outer iteration \\
2. & \quad Update the radiative heat transfer between different fuel pebble batches. \\
3. & \quad For $k = 1,\ldots,N$. Where $N$ is the total number of pebble batches \\
4. & \qquad Do: \hfill \# Inner iteration \\
5. & \qquad\quad Update temperature-dependent pebble material properties ($\lambda_{b,k}$, $\rho_{b,k}$, $c_{p,b,k}$). \\
6. & \qquad\quad Solve the fuel pebble temperature distribution [Eq.~(\ref{eqn:pebble_heat})]. \\
7. & \qquad\quad When the temperatures of all layers within the pebble have converged, break \\
8. & \qquad End Do \\
9. & \quad End For \\
10. & \quad When the net radiative heat exchange summed over all pebble batches falls below the prescribed tolerance, break \\
11. & End Do \\
12. & Update the representative fuel kernel temperature [Eq.~(\ref{eqn:rep_fue_temp})] and moderator temperature [Eq.~(\ref{eqn:rep_mod_temp})]. \\
13. & Update the effective heat capacity [Eq.~(\ref{eqn:eff_heat_capacity})] and the heat capacity correction term [Eq.~(\ref{eqn:q_rho_c})] for the macroscopic solid temperature field. \\
\bottomrule
\end{tabular}
\medskip

\subsubsection{Full Coupling: The Rigorous NLE Scheme}
\label{sec:rigorous_nle}

Building upon the multi-batch fuel pebble temperature solution algorithm (Algorithm~\ref{alg:pebble_temp}), the computational procedure for JSNK with standard nonlinear elimination is described below. The eliminated residual function $\mathbit{F}_{\mathrm{NLE}}$ is defined as:
\begin{equation}
\mathbit{F}(\mathbit{x})_{\mathrm{NLE}} = \begin{bmatrix} \mathbit{F}_{\mathrm{neut}}(\mathbit{x}, \mathbit{g}(\mathbit{x})) \\ \mathbit{F}_{\mathrm{ther}}(\mathbit{x}, \mathbit{g}(\mathbit{x})) \end{bmatrix}, \quad \mathbit{x} = \begin{bmatrix} \mathbit{x}_{\mathrm{neut}} \\ \mathbit{x}_{\mathrm{ther}} \end{bmatrix}
\label{eqn:F_nle}
\end{equation}

In contrast to the original residual function ($\mathbit{F}$), the fuel pebble temperature variables $\mathbit{x}_{\mathrm{peb}}$ are replaced by the mapping function $\mathbit{g}$. Consequently, the new residual function excludes variables related to the multi-batch fuel pebbles, retaining only the macroscopic neutronic and thermal-hydraulic variables. The JSNK method employing this residual function is referred to as the JSNK-NLE scheme; its workflow is detailed in Algorithm~\ref{alg:jsnk_nle}.

\medskip
\noindent\refstepcounter{algorithm}\label{alg:jsnk_nle}
\textbf{Algorithm \thealgorithm: JSNK with Standard Nonlinear Elimination (JSNK-NLE)}

\nopagebreak\smallskip
\noindent\begin{tabular}{@{} r p{0.88\textwidth} @{}}
\toprule
\multicolumn{2}{@{} p{\textwidth} @{}}{\textbf{Input:} Set initial guess $\mathbit{x}^{(0)}$.} \\
\midrule
1. & For $k = 0, 1, \ldots$ until converged \hfill \# Newton iteration \\
2. & \quad Evaluate the standard NLE residual function: $\mathbit{F}_{\mathrm{NLE}}(\mathbit{x}^{(k)})$ based on the multi-batch pebble mapping function: $\mathbit{x}_{\mathrm{peb}} = \mathbit{g}(\mathbit{x}_{\mathrm{neut}},\mathbit{x}_{\mathrm{ther}})$ [Eq.~(\ref{eqn:pebble_mapping})]. \\
3. & \quad If $\|\mathbit{F}_{\mathrm{NLE}}(\mathbit{x}^{(k)})\| < \varepsilon$, break \\
4. & \quad Evaluate the Jacobian based on $\mathbit{F}_{\mathrm{NLE}}(\mathbit{x}^{(k)})$ [Eq.~(\ref{eqn:F_nle})]. \\
   & \quad In each function evaluation, the multi-batch pebble mapping function is called: \\
   & \quad $\mathbit{x}_{\mathrm{peb}} = \mathbit{g}(\mathbit{x}_{\mathrm{neut}},\mathbit{x}_{\mathrm{ther}})$. \\
5. & \quad Solve the linear system $\mathbit{J}(\mathbit{x}^{(k)})\delta\mathbit{x} = -\mathbit{F}(\mathbit{x}^{(k)})$ by Krylov subspace iterations. \\
6. & \quad Update solution vector: $\mathbit{x}^{(k+1)} = \mathbit{x}^{(k)} + \delta\mathbit{x}$ \\
7. & End For \\
\bottomrule
\end{tabular}
\medskip

The standard NLE scheme is a rigorous nonlinear elimination algorithm that is entirely free of lagged-updating errors. However, this exactness comes at a prohibitive computational cost: each function evaluation within the Jacobian construction requires the multi-batch pebble temperature field $\mathbit{x}_{\mathrm{peb}}$ to be solved to full convergence. This nested iterative loop imposes an immense computational overhead on the JSNK-NLE scheme, particularly when a large number of pebble batches is involved.

\subsubsection{Loose Coupling: The Operator-Split NLE Scheme}
\label{sec:loose_coupling}

To reduce the computational cost of the JSNK-NLE scheme, a practical approach is to minimize the number of calls to the multi-batch pebble temperature solver. Specifically, the solver is invoked only during the residual evaluation at the start of each Newton step (Algorithm~\ref{alg:jsnk_nle}, step~2), while the pebble parameters are held fixed during Jacobian evaluations (Algorithm~\ref{alg:jsnk_nle}, step~4). This strategy was investigated in an earlier study~\cite{Liu2022thesis}. The residual function employed for the Jacobian evaluation in this scheme is given in Eq.~(\ref{eqn:F_nle_os}), and the corresponding solution procedure is detailed in Algorithm~\ref{alg:jsnk_nle_os}.
\begin{equation}
\mathbit{F}(\mathbit{x})_{\mathrm{NLE-OS}}=\left[\begin{matrix}\mathbit{F}_{\mathrm{neut}}(\mathbit{x},\mathbit{x}_{\mathrm{peb}}^{\mathrm{Fixed}})\\\mathbit{F}_{\mathrm{ther}}(\mathbit{x},\mathbit{x}_{\mathrm{peb}}^{\mathrm{Fixed}})\end{matrix}\right],\ \ \mathbit{x}=\left[\begin{matrix}\mathbit{x}_{\mathrm{neut}}\\\mathbit{x}_{\mathrm{ther}}\end{matrix}\right]
\label{eqn:F_nle_os}
\end{equation}

\medskip
\noindent\refstepcounter{algorithm}\label{alg:jsnk_nle_os}
\textbf{Algorithm \thealgorithm: JSNK with Operator-Split NLE (JSNK-NLE-OS)}

\nopagebreak\smallskip
\noindent\begin{tabular}{@{} r p{0.88\textwidth} @{}}
\toprule
\multicolumn{2}{@{} p{\textwidth} @{}}{\textbf{Input:} Set initial guess $\mathbit{x}^{(0)}$.} \\
\midrule
1. & For $k = 0, 1, \ldots$ until converged \hfill \# Newton iteration \\
2. & \quad Evaluate the standard NLE residual function: $\mathbit{F}_{\mathrm{NLE}}(\mathbit{x}^{(k)})$ based on the multi-batch pebble mapping function: $\mathbit{x}_{\mathrm{peb}} = \mathbit{g}(\mathbit{x})$ and set a value for $\mathbit{x}_{\mathrm{peb}}^{\mathrm{Fixed}} = \mathbit{x}_{\mathrm{peb}}$. \\
3. & \quad If $\|\mathbit{F}_{\mathrm{NLE}}(\mathbit{x}^{(k)})\| < \varepsilon$, break \\
4. & \quad Evaluate the Jacobian based on $\mathbit{F}_{\mathrm{NLE-OS}}(\mathbit{x}^{(k)})$ [Eq.~(\ref{eqn:F_nle_os})]. \\
   & \quad In each function evaluation, the multi-batch pebble parameters $\mathbit{x}_{\mathrm{peb}}^{\mathrm{Fixed}}$ are kept frozen. \\
5. & \quad Solve the linear system $\mathbit{J}(\mathbit{x}^{(k)})\delta\mathbit{x} = -\mathbit{F}(\mathbit{x}^{(k)})$ by Krylov subspace iterations. \\
6. & \quad Update solution vector: $\mathbit{x}^{(k+1)} = \mathbit{x}^{(k)} + \delta\mathbit{x}$ \\
7. & End For \\
\bottomrule
\end{tabular}
\medskip

This scheme employs a classic operator-splitting strategy within the Newton--Krylov framework: the high-fidelity multi-batch pebble temperature field is updated only at the beginning of each Newton iteration, while during the subsequent Jacobian evaluation the pebble-related feedback is held frozen. This effectively decouples the macroscopic physics from the microscopic multi-batch fuel pebble response, thereby minimizing computational cost. This scheme is referred to as \textbf{JSNK-NLE-OS} in this work.

While the JSNK-NLE-OS approach reduces the computational burden of multi-batch pebble calculations, it introduces an inherent limitation. Since the multi-batch pebble temperatures remain fixed during the Jacobian evaluation, they cannot respond to feedback from the neutronic and thermal-hydraulic fields. This breaks the tight coupling among the neutronics, fuel pebble, and thermal-hydraulics fields, leading to an inexact Jacobian. Consequently, excessive errors in the Jacobian can produce inaccurate Newton descent directions, causing the superlinear convergence to degrade to a linear rate, as demonstrated by the numerical results in Section~\ref{sec:results}.

\subsection{The Proposed Equivalent Low-order (EL) NLE Technique}
\label{sec:proposed_el}

To mitigate the high computational cost of JSNK-NLE while restoring the rapid nonlinear convergence degraded in JSNK-NLE-OS, this paper proposes a JSNK method based on the Equivalent Low-order Nonlinear Elimination technique (designated as JSNK-NLE-EL). The following sections first introduce the low-order pebble model, then the detailed computational procedure, and conclude with a qualitative comparison between the proposed and traditional nonlinear elimination techniques.

\subsubsection{Construction of the Low-order Model}
\label{sec:low_order_model}

First, a low-order fuel pebble model must be established, utilizing the standard one-dimensional heat conduction differential equation as its governing equation. The primary distinction lies in the material properties, which are homogenized across all fuel pebble batches. Equivalent properties --- including density, heat capacity, and thermal conductivity --- are calculated based on the volume fraction of each batch as follows:
\begin{equation}
\bar{\lambda}_b\triangleq\sum_{k=1}^{N} p_k\lambda_{b,k}
\label{eqn:avg_lambda}
\end{equation}
\begin{equation}
\overline{\rho c_p}\triangleq\sum_{k=1}^{N} p_k(\rho c_p)_k
\label{eqn:avg_rho_cp}
\end{equation}
\begin{equation}
\bar{q}_b\triangleq\sum_{k=1}^{N} p_k q_{b,k}\equiv\frac{q_{\mathrm{fis}}}{1-\varepsilon}
\label{eqn:avg_q}
\end{equation}
where $\bar{\lambda}_b$, $\overline{\rho c_p}$ and $\bar{q}_b$ represent the homogenized average thermal conductivity ($\mathrm{W}{\cdot}\mathrm{m}^{-1}{\cdot}\mathrm{K}^{-1}$), average volumetric heat capacity ($\mathrm{J}{\cdot}\mathrm{m}^{-3}{\cdot}\mathrm{K}^{-1}$), and average heat source density ($\mathrm{W}{\cdot}\mathrm{m}^{-3}$).

The boundary conditions for the low-order fuel pebble model are also volume-weighted based on the fraction of each pebble batch, defined as follows:
\begin{equation}
\left.\frac{d\overline{T_b}}{dr}\right|_{r=0}=0
\label{eqn:low_order_bc_center}
\end{equation}
\begin{equation}
A_{\mathrm{peb}} \bar{\lambda}_b \left. \frac{\mathrm{d} \overline{T_b}}{\mathrm{d}r} \right|_{r=R} = \sum_{\mathrm{adj}} \lambda_{\mathrm{eff},b} \frac{A_{\mathrm{adj}}}{h_{\mathrm{adj}}} (T_{s,\mathrm{adj}} - \overline{T_b(R)}) + \alpha_{\mathrm{conv}} (T_g - \overline{T_b(R)}) \Delta V_{\mathrm{mac}}
\label{eqn:low_order_bc_surface}
\end{equation}
In which, $\overline{T_b(R)}$ denotes the average surface temperature of the multi-batch pebbles, defined as in Eq.~(\ref{eqn:avg_surface_temp}).

In contrast to the multi-batch model, the heat transfer at the outer surface of the low-order model accounts only for conduction and convection. Radiative heat transfer is excluded because the sum of the net radiative exchange between all fuel pebble batches within a single macro-grid cell is zero. This follows from an algebraic identity: summing the surface radiative-exchange term of Eq.~(\ref{eqn:bc_surface}) over all batches $k$ weighted by their volume fractions $p_k$ gives Eq.~(\ref{eqn:inter_batch_zero}):
\begin{equation}
\sum_{k=1}^{N} p_k A_{\mathrm{peb}}\frac{\epsilon_k}{\sum_{m}p_m\epsilon_m}\sum_{m=1}^{N}p_m\epsilon_m\,\sigma\bigl(T_{b,m}^{4}-T_{b,k}^{4}\bigr)
=A_{\mathrm{peb}}\sigma\Bigl[\sum_{m}p_m\epsilon_m\,T_{b,m}^{4}-\sum_{k}p_k\epsilon_k\,T_{b,k}^{4}\Bigr]=0 ,
\label{eqn:inter_batch_zero}
\end{equation}
where the last equality follows from the antisymmetry of $T_{b,m}^{4}-T_{b,k}^{4}$, independently of the batch temperatures or of the temperature dependence of the emissivities. Inter-batch radiation is therefore an internal, energy-conserving redistribution within a macro-cell and cannot appear in the homogenized pebble equation; this is consistent with the already radiation-free mean (macroscopic) energy equation. The coupling does, however, set the spread of the individual batch temperatures about the mean; in NLE-EL this batch-resolved information is not discarded, because the low-order model supplies only the Jacobian while the correction $\mathbit{\delta}_{\mathrm{LO}}$, refreshed by the high-fidelity solve each Newton step, retains the batch-resolved offset.

Based on the aforementioned material properties and boundary conditions, the temperature distribution of the low-order fuel pebble model can be determined. The solution utilizes the nodal method, employing an identical radial discretization as that used in the multi-batch module.

Unlike the multi-batch pebbles temperature solving procedure in Algorithm~\ref{alg:pebble_temp}, the low-order model involves a single homogenized batch, thereby eliminating the need for inter-batch iterations. Furthermore, since the material properties of the low-order model are homogenized from the multi-batch properties and treated as independent of the low-order model's own temperature, the iteration loop between temperature and material properties is also bypassed. Consequently, the computational cost of the low-order model is significantly lower than that of the multi-batch model. Despite this reduction, the low-order model preserves the coupling effects between the pebble temperature field and other physics: its temperature responds dynamically to variations in the macroscopic neutronic and thermal-hydraulic parameters. To facilitate the subsequent discussion, the temperature calculation process for the low-order fuel pebble model is represented by the following functional mapping:
\begin{equation}
\mathbit{x}_{\mathrm{peb}}^{\mathrm{LO}}=\bar{\mathbit{g}}(\mathbit{x}_{\mathrm{neut}},\mathbit{x}_{\mathrm{ther}})
\label{eqn:low_order_mapping}
\end{equation}

Furthermore, to account for the discrepancy between the low-order model and the multi-batch model, the difference $\mathbit{\delta}_{\mathrm{LO}}$ is defined as:
\begin{equation}
\mathbit{\delta}_{\mathrm{LO}}=\mathbit{g}(\mathbit{x})-\bar{\mathbit{g}}(\mathbit{x})
\label{eqn:delta_LO}
\end{equation}

\subsubsection{Implementation of the JSNK-NLE-EL Framework}
\label{sec:nle_el_impl}

First, a new residual function, $\mathbit{F}_{\mathrm{NLE-EL}}$, is defined based on the low-order model in Eq.~(\ref{eqn:low_order_mapping}). Utilizing this residual function, we can define the JSNK method based on the Equivalent Low-order Nonlinear Elimination (JSNK-NLE-EL), the computational procedure of which is detailed in Algorithm~\ref{alg:jsnk_nle_el}.
\begin{equation}
\mathbit{F}_{\mathrm{NLE-EL}}(\mathbit{x})=\left[\begin{matrix}\mathbit{F}_{\mathrm{neut}}(\mathbit{x},\bar{\mathbit{g}}(\mathbit{x})+\mathbit{\delta}_{\mathrm{LO}})\\\mathbit{F}_{\mathrm{ther}}(\mathbit{x},\bar{\mathbit{g}}(\mathbit{x})+\mathbit{\delta}_{\mathrm{LO}})\end{matrix}\right],\ \ \mathbit{x}=\left[\begin{matrix}\mathbit{x}_{\mathrm{neut}}\\\mathbit{x}_{\mathrm{ther}}\end{matrix}\right]
\label{eqn:F_nle_el}
\end{equation}

\medskip
\noindent\refstepcounter{algorithm}\label{alg:jsnk_nle_el}
\textbf{Algorithm \thealgorithm: JSNK with Equivalent Low-order NLE (JSNK-NLE-EL)}

\nopagebreak\smallskip
\noindent\begin{tabular}{@{} r p{0.88\textwidth} @{}}
\toprule
\multicolumn{2}{@{} p{\textwidth} @{}}{\textbf{Input:} Set initial guess $\mathbit{x}^{(0)}$.} \\
\midrule
1. & For $k = 0, 1, \ldots$ until converged \hfill \# Newton iteration \\
2. & \quad Evaluate the standard NLE residual function: $\mathbit{F}_{\mathrm{NLE}}(\mathbit{x}^{(k)})$ based on the multi-batch pebble mapping function $\mathbit{g}(\mathbit{x})$ and update the low-order model correction $\mathbit{\delta}_{\mathrm{LO}}$ [Eq.~(\ref{eqn:delta_LO})]. \\
3. & \quad If $\|\mathbit{F}_{\mathrm{NLE}}(\mathbit{x}^{(k)})\| < \varepsilon$, break \\
4. & \quad Assemble the approximate Jacobian $\hat{\mathbit{J}}(\mathbit{x}^{(k)}) = \partial\mathbit{F}_{\mathrm{NLE-EL}}/\partial\mathbit{x}$ from Eq.~(\ref{eqn:F_nle_el}), with $\mathbit{\delta}_{\mathrm{LO}}$ held fixed. \\
   & \quad In each function evaluation, the low-order fuel pebble function mapping $\bar{\mathbit{g}}(\mathbit{x})$ [Eq.~(\ref{eqn:low_order_mapping})] is called, and the multi-batch pebble parameters are updated by $\mathbit{x}_{\mathrm{peb}} = \bar{\mathbit{g}}(\mathbit{x}) + \mathbit{\delta}_{\mathrm{LO}}$. \\
5. & \quad Solve the linear system $\hat{\mathbit{J}}(\mathbit{x}^{(k)})\,\delta\mathbit{x} = -\mathbit{F}_{\mathrm{NLE}}(\mathbit{x}^{(k)})$ by Krylov subspace iterations. \\
6. & \quad Update solution vector: $\mathbit{x}^{(k+1)} = \mathbit{x}^{(k)} + \delta\mathbit{x}$ \\
7. & End For \\
\bottomrule
\end{tabular}

\noindent{\footnotesize Note: $\mathbit{F}_{\mathrm{NLE}}$ is the exact NLE residual used for both the convergence test and the right-hand side; only the Jacobian is approximated, by $\hat{\mathbit{J}}$.}\par
\medskip

Distinct from the JSNK-NLE and JSNK-NLE-OS scheme, the JSNK-NLE-EL approach assembles the Jacobian from the residual function $\mathbit{F}_{\mathrm{NLE-EL}}$ within each Newton iteration. During this evaluation, the multi-batch pebble parameters are derived via the low-order mapping: $\mathbit{x}_{\mathrm{peb}}^{\mathrm{LO}} = \bar{\mathbit{g}}(\mathbit{x})$. It should be noted that the correction term $\mathbit{\delta}_{\mathrm{LO}}$ remains constant throughout the Krylov subspace projection and is updated only at the onset of each Newton iteration.

The term ``Low-order'' refers to the substitution of the high-fidelity multi-batch model with a simplified fuel pebble model when evaluating the Jacobian matrix. While computationally inexpensive, this low-order model can capture the coupling between the pebble temperature field and macroscopic physics with sufficient accuracy. This ensures the numerical integrity of the Jacobian, maintaining the convergence and stability of the Newton method.

The term ``Equivalent'' signifies that the fundamental nonlinear system remains unchanged. Both the right-hand side residual vector in the Newton correction equation and the residual used to assess convergence are derived from the standard NLE residual function, $\mathbit{F}_{\mathrm{NLE}}$. This guarantees that the proposed method targets the same set of nonlinear equations as traditional NLE approaches. Consequently, the converged solution is numerically equivalent to that of the rigorous JSNK-NLE scheme, with discrepancies at the level of the prescribed nonlinear tolerance, ensuring no loss in physical accuracy.

Formally, the equivalence of JSNK-NLE-EL is at the level of the nonlinear system being solved rather than of an exact pointwise residual identity. In both schemes the residual used for convergence assessment and the right-hand side of the Newton equation are evaluated from the standard NLE residual $\mathbit{F}_{\mathrm{NLE}}(\mathbit{x})=\mathbit{F}(\mathbit{x},\mathbit{g}(\mathbit{x}))$ with the full multi-batch mapping $\mathbit{g}$; NLE-EL differs only in the Jacobian, where the sensitivity $\partial\mathbit{g}/\partial\mathbit{x}$ is replaced by that of the low-order map, $\partial\bar{\mathbit{g}}/\partial\mathbit{x}$ (the offset $\mathbit{\delta}_{\mathrm{LO}}$ being held fixed during the evaluation) --- an inexact-Newton formulation with an exact residual and an approximate Jacobian. Because the approximate Jacobian $\hat{\mathbit{J}}$ is bounded and nonsingular in a neighbourhood of the solution (a standard assumption for Newton-type methods on the local regularity of the problem, not a result proved here), a converged fixed point $\mathbit{x}^{\ast}$ of the NLE-EL iteration must satisfy $\mathbit{F}_{\mathrm{NLE}}(\mathbit{x}^{\ast})=\mathbit{0}$: from $\hat{\mathbit{J}}(\mathbit{x}^{(k)})\,\delta\mathbit{x}^{(k)}=-\mathbit{F}_{\mathrm{NLE}}(\mathbit{x}^{(k)})$ and $\delta\mathbit{x}^{(k)}\to\mathbit{0}$, boundedness of $\hat{\mathbit{J}}$ gives $\|\mathbit{F}_{\mathrm{NLE}}(\mathbit{x}^{(k)})\|\le\|\hat{\mathbit{J}}(\mathbit{x}^{(k)})\|\,\|\delta\mathbit{x}^{(k)}\|\to0$, hence $\mathbit{F}_{\mathrm{NLE}}(\mathbit{x}^{\ast})=\mathbit{0}$ by continuity. The low-order model therefore affects only the Newton path (and hence the iteration count), not the converged solution. In the numerical tests of Section~\ref{sec:results}, the iteration counts of NLE-EL remain comparable to those of the rigorous NLE scheme.

To make this precise, let $\mathbit{A}\equiv\mathbit{F}_{\mathrm{NLE}}'(\mathbit{x}^{\ast})$, $\hat{\mathbit{J}}_{\ast}\equiv\hat{\mathbit{J}}(\mathbit{x}^{\ast})$, $\mathbit{M}_{\ast}\equiv I-\hat{\mathbit{J}}_{\ast}^{-1}\mathbit{A}$, $\kappa\equiv\|\mathbit{M}_{\ast}\|$ for a fixed norm, and $\rho_{\ast}\equiv\rho(\mathbit{M}_{\ast})$. Under the standard assumptions that $\mathbit{F}_{\mathrm{NLE}}$ is continuously differentiable near $\mathbit{x}^{\ast}$ and $\hat{\mathbit{J}}$ is continuous and invertible at $\mathbit{x}^{\ast}$, the NLE-EL iteration converges locally linearly if $\kappa<1$; the norm-independent condition $\rho_{\ast}<1$ is equivalent to the existence of a weighted Euclidean norm in which $\kappa<1$ (Appendix~\ref{app:convergence}). With inexact linear solves with residual $\mathbit{r}_k=\mathbit{F}_{\mathrm{NLE}}(\mathbit{x}^{(k)})+\hat{\mathbit{J}}(\mathbit{x}^{(k)})\,\delta\mathbit{x}^{(k)}$ satisfying $\|\mathbit{r}_k\|\le\eta_k\|\mathbit{F}_{\mathrm{NLE}}(\mathbit{x}^{(k)})\|$, the error satisfies $\|e_{k+1}\|\le(\kappa+C\eta_k+o(1))\|e_k\|$. In NLE-EL, $\hat{\mathbit{J}}_{\ast}-\mathbit{A}=-(\partial\mathbit{F}/\partial\mathbit{g})(\partial\mathbit{\delta}_{\mathrm{LO}}/\partial\mathbit{x})$ is generally nonzero, so only linear convergence is guaranteed and no quadratic rate is claimed. A complete proof is given in Appendix~\ref{app:convergence}; see also the standard inexact-Newton theory~\cite{Dembo1982,Kelley2003}.

The approximate Jacobian does not include two derivative terms: the temperature derivatives of the homogenized properties in Eqs.~(\ref{eqn:avg_lambda})--(\ref{eqn:avg_q}) (their property--temperature coupling is carried by the exact residual through $\mathbit{\delta}_{\mathrm{LO}}$), and the derivative of the inter-batch radiative exchange with respect to the macroscopic fields (only the volume-averaged pebble response is retained). Neither omission affects the fixed point---the residual and right-hand side always use the full multi-batch mapping---and the resulting effect on the iteration count is consistent with the strong-heterogeneity tests in Section~\ref{sec:sensitivity}.

\subsection{Comparative Analysis of Different NLE Strategies}
\label{sec:comparative}

The comparison of different nonlinear elimination variants is given in Table~\ref{tab:nle_comparison}. The JSNK-NLE scheme represents a mathematically rigorous nonlinear elimination approach. It requires a full solution of the multi-batch fuel pebble temperature at every evaluation of the residual function. Since all physics variables are updated synchronously, the method preserves the theoretically robust second-order convergence characteristic of Newton's method. The primary drawback is the prohibitive computational overhead, as the multi-batch pebble model must be resolved as many times as the residual function is evaluated.

\begin{table}[!htbp]
\centering
\caption{Comparison of Different Nonlinear Elimination Variants for HTGR Multi-Batch Pebble Calculations}
\label{tab:nle_comparison}
\small
\begin{tabular}{|p{2.4cm}|p{3.5cm}|p{3.5cm}|p{3.5cm}|}
\hline
\textbf{Feature} & \textbf{JSNK-NLE} & \textbf{JSNK-NLE-OS} & \textbf{JSNK-NLE-EL} \newline \textbf{(Proposed)} \\
\hline
Mathematical Feature & Full Coupling; mathematically exact. & Loosely coupled & Equivalent Low-order elimination. \\
\hline
Pebble Update Frequency & Updated in every residual function in Jacobian evaluation. & Updated once per Newton iteration; fixed during Jacobian evaluation. & High-fidelity update once per Newton iteration; Low-order update during Jacobian \\
\hline
Convergence Behavior & Superlinear; highly robust & Potentially slow; often requires more Newton iterations. & Robust; iteration counts comparable to NLE in all tested cases. \\
\hline
Computational Cost & Very High; limited by frequent multi-batch model calls. & Low; multi-batch calls equal the number of Newton iterations. & Optimal; maintains low-cost Newton updates with fewer Krylov iterations. \\
\hline
\end{tabular}
\end{table}

In the JSNK-NLE-OS scheme, the multi-batch pebble temperatures are updated only once at the beginning of each Newton iteration and remain fixed throughout the subsequent Krylov iterations. This method significantly reduces the computational burden, as the number of multi-batch model evaluations is strictly limited to the number of Newton iterations. Because the pebble parameters do not respond to fluctuations during Jacobian evaluation, the Jacobian becomes mathematically inexact. This inconsistency often leads to degraded convergence rates and a marked increase in the total number of Newton iterations.

The JSNK-NLE-EL scheme offers a smart balance between accuracy and speed. Similar to the NLE-OS variant, it updates the high-fidelity multi-batch model only once per Newton iteration. However, it constructs an equivalent low-order pebble model to replace the high-fidelity model during Jacobian evaluation. By employing the low-order model to evaluate the Jacobian, the method captures the essential coupling between the pebble temperature and macroscopic fields that the NLE-OS scheme ignores. This approach maintains the high computational efficiency of the NLE-OS scheme while restoring the robust convergence behavior and numerical integrity associated with the rigorous NLE method, effectively preventing the degradation of convergence rate.

Finally, it is worth clarifying the relation of NLE-EL to spatial-domain nonlinear preconditioners such as ASPIN and multiplicative Schwarz. Those methods act on the spatial-decomposition axis of the (already reduced) macroscopic system, whereas NLE-EL acts on the multi-scale axis by eliminating the pebble variables and replacing their Jacobian sensitivity with a low-order surrogate. The two strategies are therefore complementary rather than competing, and could in principle be combined. A direct head-to-head comparison is a separate research task: it would require implementing a spatial-domain preconditioner in the same framework and designing a benchmark in which both axes are simultaneously active, and it is therefore not pursued in this paper.

\section{Numerical Results and Discussion}
\label{sec:results}

In this section, the proposed JSNK-NLE-EL scheme is rigorously evaluated through a series of numerical tests. The primary objective is to demonstrate that the JSNK-NLE-EL approach maintains the mathematical exactness and convergence stability of the original JSNK-NLE scheme while achieving a computational efficiency exceeding that of the JSNK-NLE-OS scheme. The above NLE-EL schemes are all implemented in the TAIHANG code, an integrated 3D multiphysics fully-coupled analysis platform for HTGR, developed by the Institute of Nuclear and New Energy Technology at Tsinghua University.

The assessment is organized as following. Section~\ref{sec:computational_model} defines the computational model and test cases. In Sections~\ref{sec:steady_comparison} and~\ref{sec:transient_comparison}, the method is examined under both steady-state and transient conditions, focusing on the convergence, accuracy, and computational overhead. Finally, in Section~\ref{sec:cross_code}, the proposed framework is benchmarked against the industry code TINTE to provide a cross-code validation.

\subsection{Computational Model and Test Cases}
\label{sec:computational_model}

\subsubsection{Geometry and Discretization}
\label{sec:geometry}

The numerical evaluation is based on the HTR-PM reactor design~\cite{Zhang2024}, utilizing both two-dimensional ($r$-$z$) and three-dimensional ($r$-$z$-$\theta$) core models to test the robustness and efficiency of the proposed algorithms. The computational domain encompasses the pebble-bed active zone, the side/top/bottom reflectors, the core barrel, and the reactor pressure vessel.

The neutronics calculation domain boundary extends from the core center to the core barrel. A reflective boundary condition is applied at the axis ($r=0$). The extrapolated boundary conditions are enforced at the outer surfaces of the reflectors. The thermal-hydraulics domain extends from the core center to the outermost concrete biological shield. The computational domain for multi-batch fuel pebbles is restricted to the core active zone. Within each spatial mesh of the active zone, 15 distinct fuel pebble batches are considered to account for the burnup-dependent temperature distribution.

The core is discretized into 28 radial nodes and 54 axial nodes. The 2D model consists of 1,512 mesh cells. The 3D model represents a semi-core (0$^\circ$ to 180$^\circ$) divided into 15 azimuthal sectors of 12$^\circ$ each, totaling 22,680 mesh cells.

\subsubsection{Definition of Calculation Cases}
\label{sec:cases}

The specific configurations and transient parameters for the case suite are detailed in Table~\ref{tab:cases}. These cases are categorized into steady-state (S1--S2) and transient (T1--T5) scenarios, covering both 2D and 3D core geometries.

\begin{table}[!htbp]
\centering
\caption{Summary of Steady and Transient Cases}
\label{tab:cases}
\begin{tabular}{|c|c|p{5cm}|p{5cm}|}
\hline
\textbf{Case ID} & \textbf{Dimension} & \textbf{Case Description} & \textbf{Details} \\
\hline
S1 & 2D & Steady-state base case & Equilibrium state, Nominal power (250~MW) \\
\hline
S2 & 3D & Azimuthal asymmetric steady-state & Equilibrium state, non-uniform azimuthal power ($\pm$5\%) \\
\hline
T1 & 2D & Reactivity insertion transient & Positive reactivity: +0.0006 $\Delta k/k$ (0 $\sim$ 10~s, $\Delta t$ = 1~s) \\
\hline
T2 & 2D & Loss of coolant transient & Inlet mass flow: 96~kg/s $\rightarrow$ 6~kg/s (0 $\sim$ 90~s, $\Delta t$ = 1~s) \\
\hline
T3 & 2D & Power ramp transient & Nuclear Power: 250~MW $\rightarrow$ 50~MW (0 $\sim$ 100~s, $\Delta t$ = 1~s) \\
\hline
T4 & 2D & Power ramp transient with large time step & Same as T3, $\Delta t$ = 5~s \\
\hline
T5 & 3D & 3D power ramp transient & Same as T3, azimuthally non-uniform power distribution \\
\hline
\end{tabular}
\end{table}

The steady cases (S1 and S2) serve as the baseline for establishing the initial equilibrium state and verifying the numerical equivalence at steady-state calculation.

The transient suite (T1--T5) involves various multiphysics coupling under different perturbations, such as reactivity insertion, flow reduction, and power ramps. For all transient cases, a total simulation time of 100 seconds is considered. The Implicit Euler scheme is employed for time discretization with a fixed time step $\Delta t$ = 1.0~s.

Notably, Cases S2 and T5 utilize a 3D asymmetric model to examine the algorithm's robustness in handling non-uniform azimuthal distributions. Case T4 utilizes a larger time step $\Delta t$ = 5.0~s to verify the method under a larger time step. In Cases S1--S2, $k_{\mathrm{eff}}$ is solved from Eq.~(\ref{eqn:diffusion_steady}) with $k_t=1$. In Cases T3--T5, $k_t$ is solved together with the total nuclear power constraint, while $k_{\mathrm{eff}}$ remains fixed at its steady-state value. In Cases T1 and T2, $k_t$ is prescribed ($k_t=1$ in Case T2 and a prescribed ramp in Case T1), so the total power evolves freely.

\subsubsection{Numerical Settings and Convergence Criteria}
\label{sec:settings}

The Generalized Minimal Residual (GMRES) method, equipped with right-preconditioning, is employed as the linear solver within the JSNK framework. To ensure numerical stability and orthogonality in the Krylov subspace, the Modified Gram-Schmidt process is utilized during the Arnoldi procedure, with a restart of 100 and a maximum of 300 iterations. The convergence criteria are set as follows:

\textbf{Linear (Krylov) Convergence:} The GMRES iteration terminates when the relative residual meets the following threshold: $\varepsilon_{\mathrm{lin}} = 10^{-8}$.

\textbf{Nonlinear (Newton) Convergence:} The global Newton iteration is considered converged if any of the following three conditions are satisfied:
\begin{itemize}
    \item Relative Residual: $\|\mathbit{F}(\mathbit{x})\|_2 \leq \varepsilon_{\mathrm{nl}}^r \|\mathbit{F}(\mathbit{x}_0)\|_2$
    \item Relative update: $\|\delta\mathbit{x}\|_2 \leq \varepsilon_{\mathrm{nl}}^u \|\mathbit{x}\|_2$
    \item Absolute residual: $\|\mathbit{F}(\mathbit{x})\|_2 \leq \varepsilon_{\mathrm{nl}}^a$
\end{itemize}
The tolerances used in this work are $\varepsilon_{\mathrm{nl}}^r = 10^{-10}$, $\varepsilon_{\mathrm{nl}}^u = 10^{-14}$, and $\varepsilon_{\mathrm{nl}}^a = 10^{-6}$, with a maximum of 50 Newton iterations.

\textbf{Multi-batch Pebble (NLE) Convergence:} For the nonlinear elimination of pebble temperatures, a nested iteration strategy is applied:
\begin{itemize}
    \item \textbf{Inner Iterations:} Convergence is reached when the maximum variation in pebble shell temperatures satisfies $\Delta T_{\max} < 10^{-6}$, with a limit of 10 iterations.
    \item \textbf{Outer Iterations:} Convergence is reached when the net radiative heat exchange summed over all pebble batches falls below $10^{-9} \times q_{\mathrm{fis}}$, with a limit of 10 iterations.
\end{itemize}

In the JSNK-NLE scheme, dynamic convergence within the pebble temperature solver can lead to ``numerical noise'' or an inconsistent functional mapping during residual evaluations. To ensure a consistent Jacobian evaluation, the elimination procedure in NLE utilizes a fixed number of iterations (set to the maximum allowed values) rather than a variable tolerance-based exit. This ensures that the nonlinear mapping $\mathbit{g}(\mathbit{x})$ remains strictly deterministic across all Jacobian evaluations. All wall-clock (CPU) times reported in this work are serial, single-process measurements.

Accordingly, the comparisons in this section isolate the algorithmic effect of the elimination strategy and should not be read as a parallel-performance study. The pebble sub-solves are local to each macro-cell and involve no cross-process communication. The parallel performance of the framework is governed primarily by the Newton--Krylov operations---parallel Jacobian assembly and coloring, Krylov subspace iteration, and preconditioning---rather than by the local pebble solves. A full strong- and weak-scaling study of those operations is independent of NLE-EL, constitutes a separate research task, and is therefore not pursued here.

\subsection{Steady-State Results}
\label{sec:steady_comparison}

\subsubsection{Numerical Equivalence Verification}
\label{sec:steady_equivalence}

This section evaluates the numerical equivalence of the newly proposed JSNK-NLE-EL scheme in steady-state calculations. To verify its accuracy, the results obtained from the rigorous JSNK-NLE scheme are utilized as the reference solution. The benchmark cases S1 and S2, as described in Table~\ref{tab:cases}, are employed here to test.

Table~\ref{tab:steady_S1} presents a comparison of key integral parameters for Case S1, including the effective multiplication factor ($k_{\mathrm{eff}}$), maximum fuel kernel temperature, and maximum pebble surface temperature. The results demonstrate that the relative errors between the two methods are on the order of $10^{-12}$, which is near the limit of double-precision floating-point accuracy.

\begin{table}[!htbp]
\centering
\caption{Comparison of key physical parameters for different NLE schemes (Case S1)}
\label{tab:steady_S1}
\begin{tabular}{|c|c|c|}
\hline
& \textbf{NLE (Ref.\ Value)} & \textbf{NLE-EL (Rel.\ Error)} \\
\hline
$k_{\mathrm{eff}}$ & 0.9837563735807826 & 3.07$\times 10^{-12}$ \\
\hline
Max.\ fuel kernel temperature ($^\circ$C) & 940.4105273832914 & 1.39$\times 10^{-12}$ \\
\hline
Max.\ pebble surface temperature ($^\circ$C) & 908.9479138478716 & 2.47$\times 10^{-12}$ \\
\hline
Max.\ macro solid temperature ($^\circ$C) & 906.5013411704796 & 2.23$\times 10^{-13}$ \\
\hline
Max.\ macro gas temperature ($^\circ$C) & 898.8615502927316 & 2.49$\times 10^{-13}$ \\
\hline
\end{tabular}
\end{table}

\begin{figure}[t]
  \centering
  \includegraphics[width=140mm]{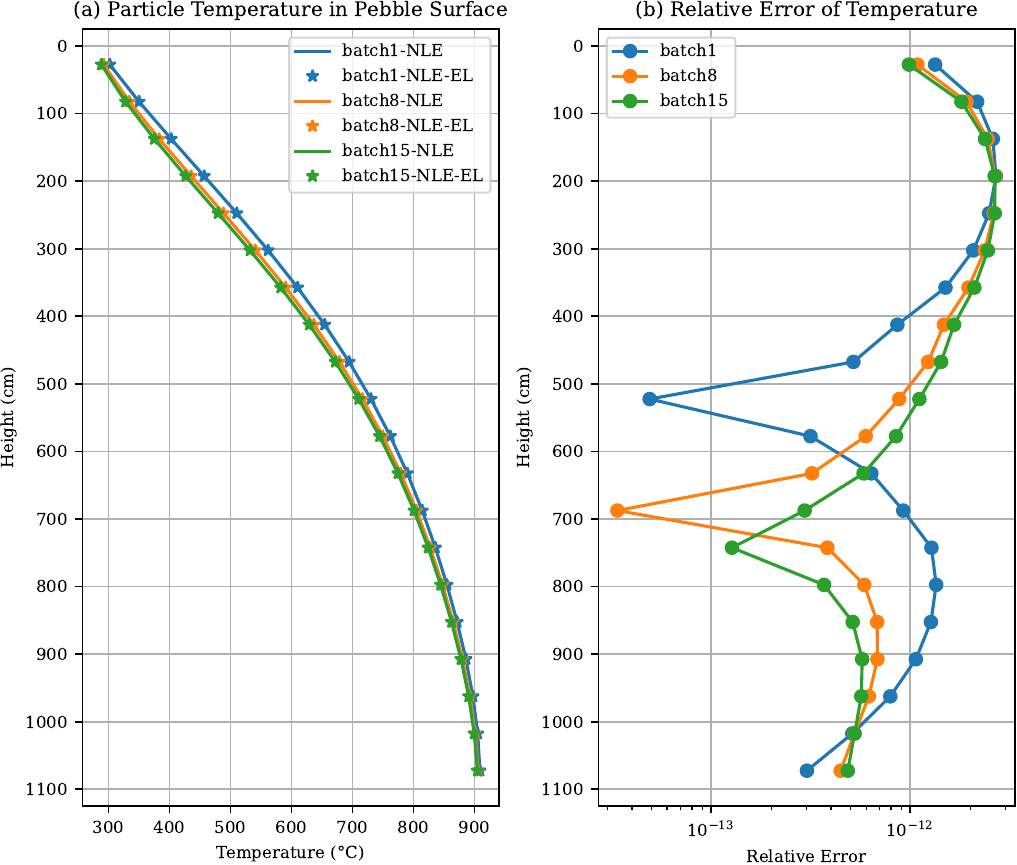}
  \caption{Comparison of multi-batch pebble surface temperature under different NLE schemes (Case S1). (a) axial pebble surface temperature distributions for representative batches; (b) relative error between NLE and NLE-EL schemes.}
  \label{fig:pebble_surface_S1}
\end{figure}

To further examine the spatial accuracy, Figure~\ref{fig:pebble_surface_S1} illustrates the axial temperature distributions and the corresponding relative errors for Case S1. Specifically, Fig.~\ref{fig:pebble_surface_S1}(a) displays the surface temperatures for representative fuel pebble batches (Batch 1, 8, and 15), while Fig.~\ref{fig:pebble_surface_S1}(b) shows that the relative errors remain consistently around $10^{-12}$ across the entire active core.

\begin{figure}[t]
  \centering
  \includegraphics[width=140mm]{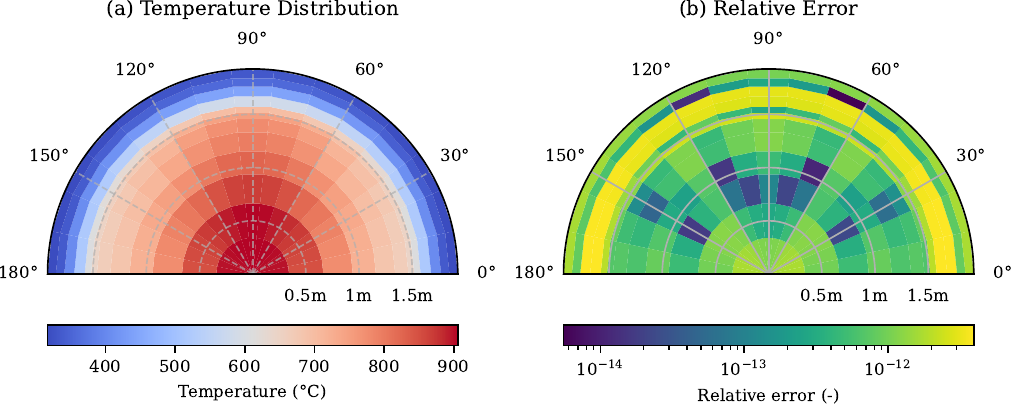}
  \caption{Comparison of macroscopic solid temperature under NLE and NLE-EL schemes (Case S2). (a) temperature distributions; (b) relative temperature error.}
  \label{fig:macro_solid_S2}
\end{figure}

Similar conclusions can be drawn from the 3D asymmetric effects benchmark analysis. Table~\ref{tab:steady_S2} summarizes the comparison of key parameters for Case S2, where the relative errors again satisfy the $10^{-12}$ threshold. Additionally, Figure~\ref{fig:macro_solid_S2} provides a comparison of the macroscopic solid temperature field, showing excellent agreement between the NLE and NLE-EL schemes.

\begin{table}[!htbp]
\centering
\caption{Comparison of key physical parameters under different NLE schemes (Case S2)}
\label{tab:steady_S2}
\begin{tabular}{|c|c|c|}
\hline
& \textbf{NLE (Ref.\ Value)} & \textbf{NLE-EL (Rel.\ Error)} \\
\hline
$k_{\mathrm{eff}}$ & 0.9692692645099562 & 5.47$\times 10^{-12}$ \\
\hline
Max.\ fuel kernel temperature ($^\circ$C) & 946.6024369626113 & 7.51$\times 10^{-12}$ \\
\hline
Max.\ pebble surface temperature ($^\circ$C) & 912.2186197607784 & 1.63$\times 10^{-12}$ \\
\hline
Max.\ macro solid temperature ($^\circ$C) & 909.9800045926847 & 1.25$\times 10^{-12}$ \\
\hline
Max.\ macro gas temperature ($^\circ$C) & 902.0151468328796 & 1.06$\times 10^{-12}$ \\
\hline
\end{tabular}
\end{table}

The numerical results demonstrate that the NLE-EL scheme converges to the same fixed point as the original NLE scheme in steady calculation. This fixed-point equivalence establishes a solid foundation for the subsequent analysis of computational efficiency and transient performance.

\subsubsection{Computational Efficiency Validation}
\label{sec:steady_efficiency}

\begin{figure}[t]
  \centering
  \includegraphics[width=110mm]{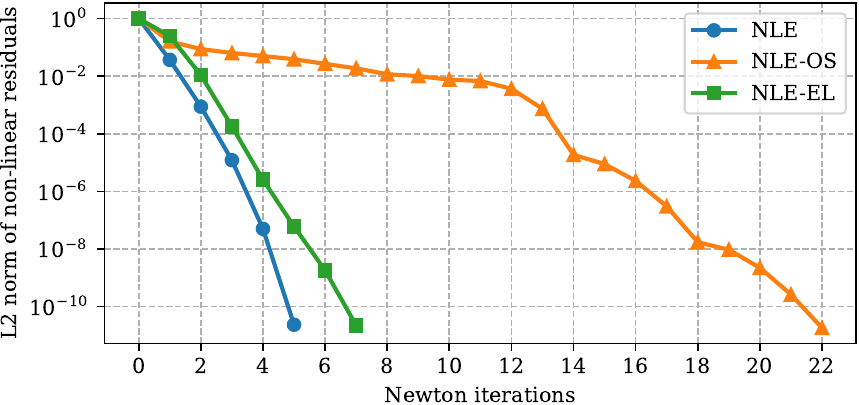}
  \caption{Comparison of nonlinear convergence history under different NLE schemes (Case S1: steady-state base case).}
  \label{fig:convergence_S1}
\end{figure}

This section evaluates the computational efficiency of the newly proposed JSNK-NLE-EL scheme in steady-state calculation. Figure~\ref{fig:convergence_S1} illustrates the convergence history of the nonlinear Newton iterations for Case S1, comparing the performance of the three NLE-based JSNK variants. To achieve a $10^{-8}$ reduction in the $L_2$ norm of the nonlinear residuals, the rigorous JSNK-NLE scheme requires only 5 iterations. The JSNK-NLE-EL scheme follows closely, reaching convergence in 7 iterations. In contrast, the JSNK-NLE-OS scheme exhibits a significantly slower convergence rate, necessitating 22 iterations to satisfy the same criteria. This is a marked improvement over the JSNK-NLE-OS scheme, which suffers from a degraded convergence rate primarily due to Jacobian inconsistency.

The computational costs and iteration counts for the different NLE schemes are compared in detail, as summarized in Table~\ref{tab:perf_S1} and Table~\ref{tab:perf_S2}. The speed-up ratio is calculated relative to the rigorous NLE scheme. Although the rigorous JSNK-NLE scheme requires the fewest Newton iterations, it suffers from a significant computational bottleneck. In each Newton iteration, the multi-batch pebble temperature must be solved during the Jacobian evaluation. This procedure is extremely time-consuming, accounting for over 95\% of the total CPU time in the NLE scheme.

\begin{table}[!htbp]
\centering
\caption{Comparison of computational performance and iteration counts for different NLE schemes (Case S1: steady-state base case)}
\label{tab:perf_S1}
\begin{tabular}{|c|c|c|c|}
\hline
& \textbf{NLE} & \textbf{NLE-OS} & \textbf{NLE-EL} \\
\hline
Total CPU Time (s) & 71.06 & 3.62 & 1.29 \\
\hline
Jacobian Evaluation Time (s) & 64.75 & 1.68 & 0.54 \\
\hline
Multi-batch Model Cost (s) & 69.08 & 0.81 & 0.34 \\
\hline
Low-order Model Cost (s) & --- & --- & 0.12 \\
\hline
Newton Iterations & 5 & 22 & 7 \\
\hline
Speed-up & 1.00$\times$ & 19.63$\times$ & 55.09$\times$ \\
\hline
\end{tabular}
\end{table}

\begin{table}[!htbp]
\centering
\caption{Comparison of computational performance and iteration counts for different NLE schemes (Case S2: 3D steady-state with azimuthally non-uniform power)}
\label{tab:perf_S2}
\begin{tabular}{|c|c|c|c|}
\hline
& \textbf{NLE} & \textbf{NLE-OS} & \textbf{NLE-EL} \\
\hline
Total CPU Time (s) & 4327.18 & 196.69 & 61.83 \\
\hline
Jacobian Evaluation Time (s) & 4312.96 & 97.75 & 29.56 \\
\hline
Multi-batch Model Cost (s) & 4320.23 & 12.88 & 5.06 \\
\hline
Low-order Model Cost (s) & --- & --- & 0.74 \\
\hline
Newton Iterations & 5 & 22 & 7 \\
\hline
Speed-up & 1.00$\times$ & 22.00$\times$ & 69.99$\times$ \\
\hline
\end{tabular}
\end{table}

The JSNK-NLE-OS scheme, by contrast, employs a lagged update for the multi-batch pebble parameters. This leads to an inconsistent nonlinear elimination, causing the Newton method to lose its characteristic superlinear convergence. Consequently, the iteration count increases significantly compared to the NLE method. However, since the expensive multi-batch pebble module is invoked less frequently, the total execution time is drastically reduced to approximately 5\% of the NLE scheme.

The proposed JSNK-NLE-EL scheme emerges as the most efficient and economical approach among the three schemes. The execution time is reduced to approximately 1/60 of that required by the NLE scheme, and constitutes only about 1/3 of the computational cost of the NLE-OS scheme. This efficiency is achieved through two key advantages: (1) Low computational overhead: The low-order model used in the Jacobian evaluation is computationally inexpensive, representing only 10\% of the total simulation time. (2) Fast convergence: Despite using a simplified model for the Jacobian evaluation, the EL framework provides a high-fidelity approximation that only adds two additional Newton iterations compared to the rigorous NLE method.

\subsection{Transient Results}
\label{sec:transient_comparison}

\subsubsection{Numerical Equivalence Verification}
\label{sec:transient_equivalence}

\begin{figure}[t]
  \centering
  \includegraphics[width=140mm]{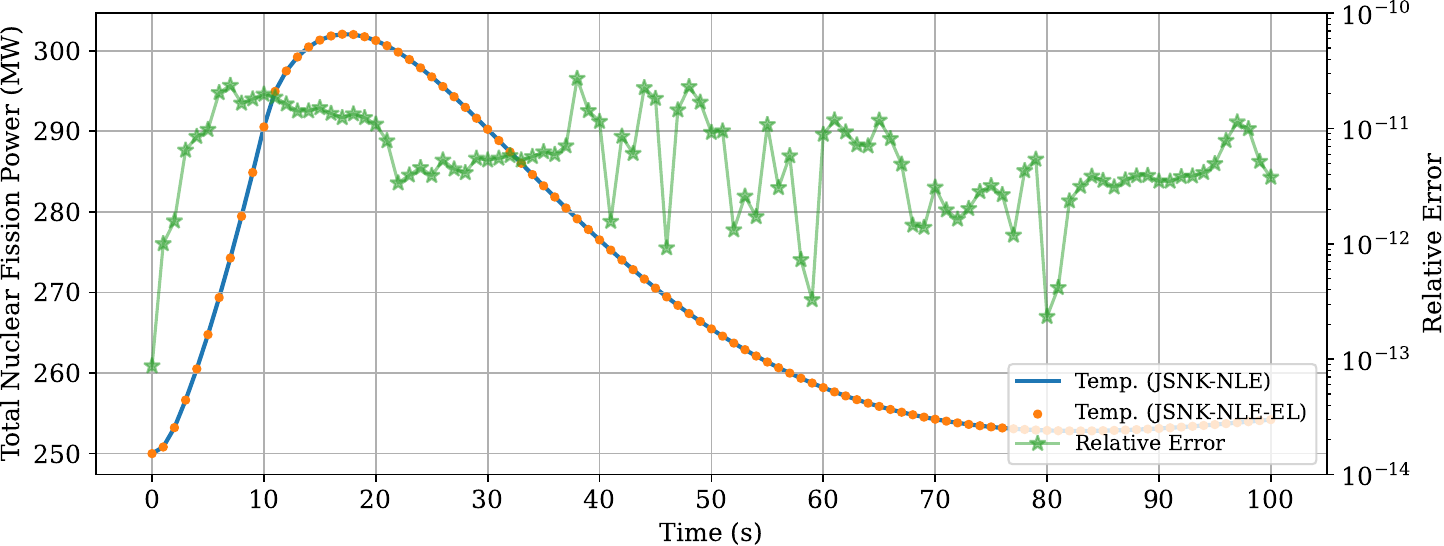}
  \caption{Transient profiles of total fission power and corresponding relative errors for Case T1 (reactivity insertion).}
  \label{fig:transient_T1}
\end{figure}

\begin{figure}[t]
  \centering
  \includegraphics[width=140mm]{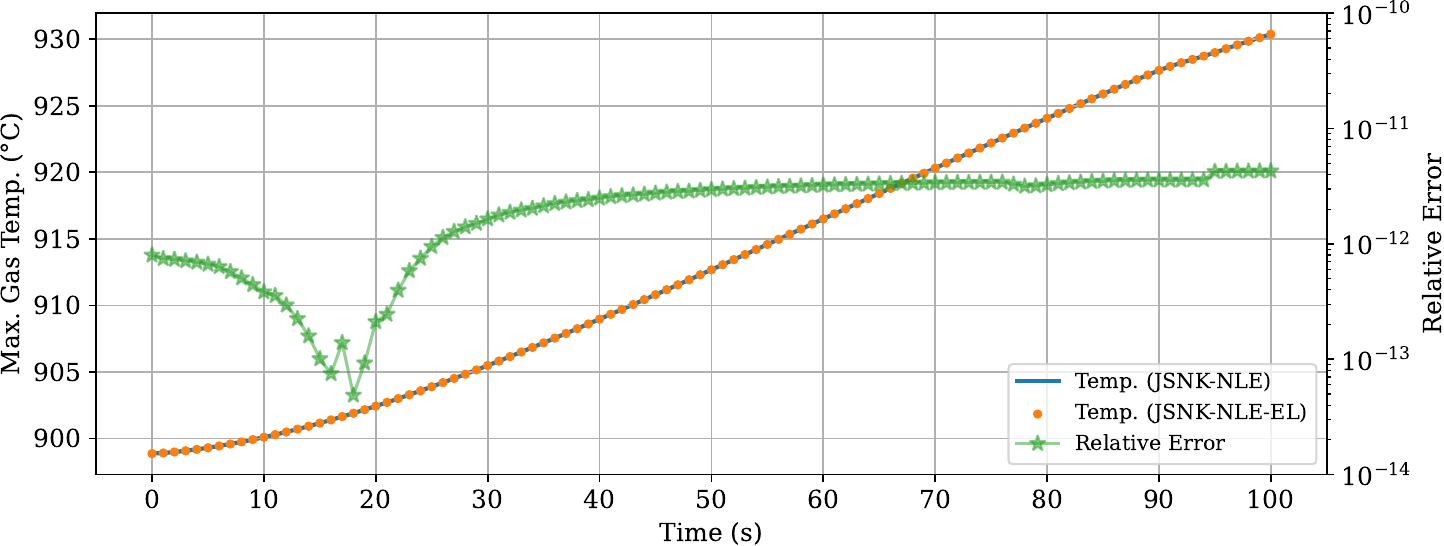}
  \caption{Transient profiles of maximum macroscopic solid temperature and corresponding relative errors for Case T2 (inlet flow reduction).}
  \label{fig:transient_T2}
\end{figure}

\begin{figure}[t]
  \centering
  \includegraphics[width=140mm]{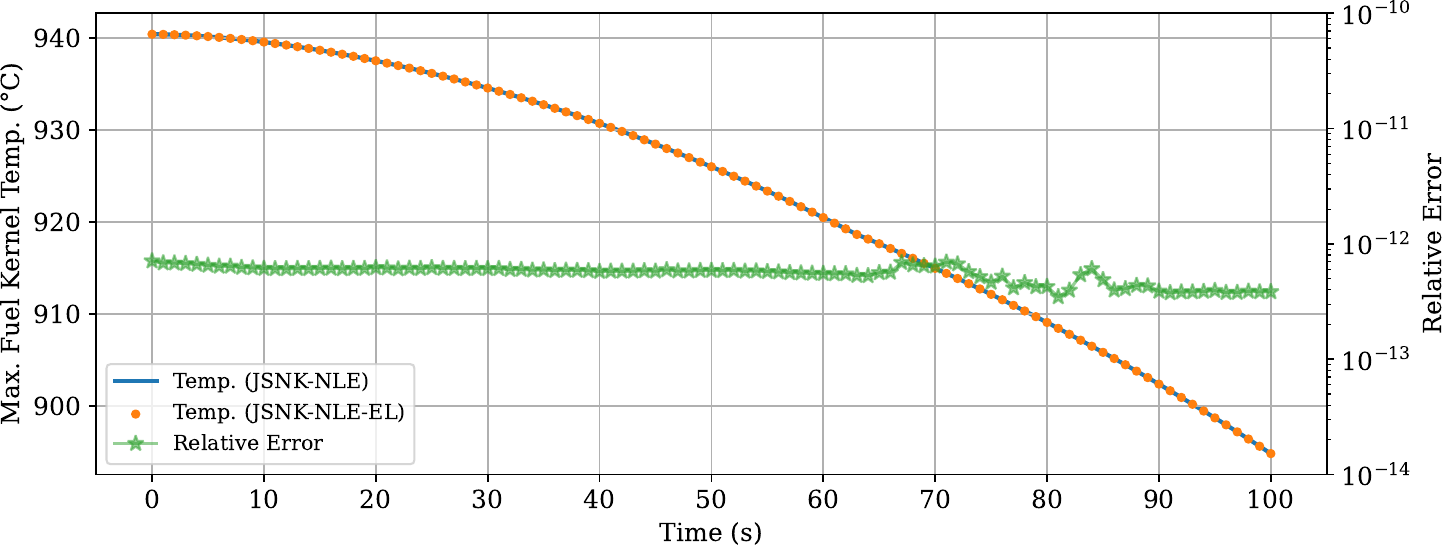}
  \caption{Transient responses of maximum fuel kernel temperature and corresponding relative errors for Case T3 (standard power ramp).}
  \label{fig:transient_T3}
\end{figure}

\begin{figure}[t]
  \centering
  \includegraphics[width=140mm]{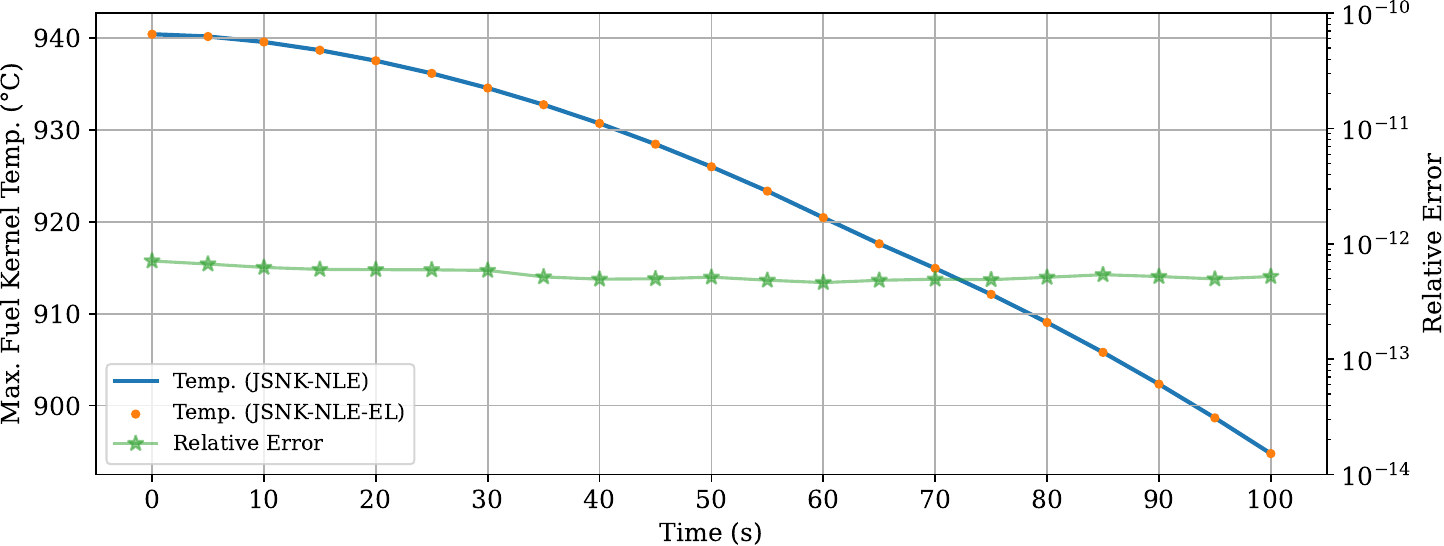}
  \caption{Transient responses of maximum fuel kernel temperature and corresponding relative errors for Case T4 (power ramp with a large time step, $\Delta t = 5$\,s).}
  \label{fig:transient_T4}
\end{figure}

\begin{figure}[t]
  \centering
  \includegraphics[width=140mm]{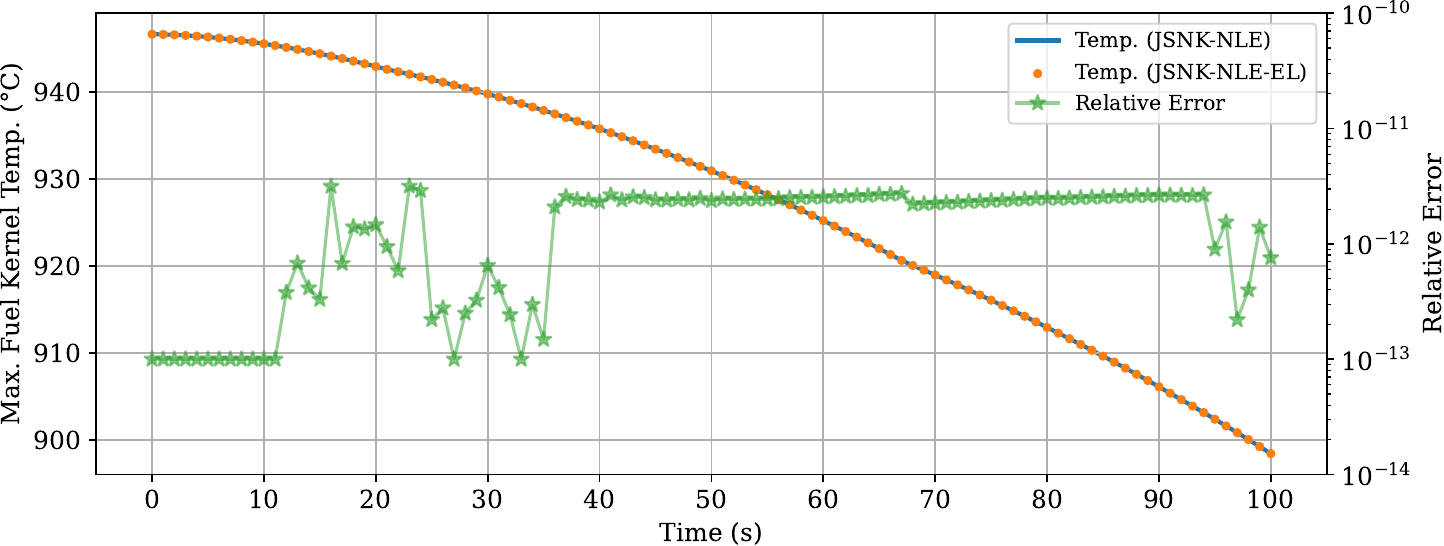}
  \caption{Transient responses of maximum fuel kernel temperature and corresponding relative errors for Case T5 (3D power ramp with azimuthally non-uniform power distribution).}
  \label{fig:transient_T5}
\end{figure}

To evaluate the numerical equivalence under dynamic conditions, Figures~\ref{fig:transient_T1} through~\ref{fig:transient_T5} illustrate the transient profiles and corresponding relative errors for benchmark cases T1 to T5, comparing the proposed JSNK-NLE-EL scheme against the rigorous JSNK-NLE reference solution.

These benchmarks encompass a variety of standard operational and accidental transients, specifically: a reactivity insertion scenario (Case T1), an inlet mass flow reduction transient (Case T2), and a core power ramp transient (Case T3). Additionally, a power ramp with an aggressive time step ($\Delta t = 5\,s$, Case T4) and a 3D asymmetric scenario under azimuthally non-uniform power distribution (Case T5) are implemented to verify the numerical consistency under large time steps and complex spatial effects, respectively.

Figure~\ref{fig:transient_T1} displays the temporal evolution of the total fission power of Case T1. Figure~\ref{fig:transient_T2} outlines the variation of the maximum macroscopic solid temperature over time in Case T2. Figures~\ref{fig:transient_T3}--\ref{fig:transient_T5} present the transient responses of the maximum fuel kernel temperature of Cases T3 $\sim$ T5.

The numerical results demonstrate that the maximum relative errors for key physical parameters remain strictly below $10^{-10}$ throughout the transient simulations. This agreement confirms the fixed-point equivalence of the JSNK-NLE-EL framework and its consistency with the rigorous NLE reference under transient calculation.

\subsubsection{Computational Efficiency Validation}
\label{sec:transient_efficiency}

After verifying the dynamic numerical equivalence of the JSNK-NLE-EL scheme, this section evaluates its computational efficiency under transient conditions. Benchmark cases T1 through T5 serve as the test suite, with the detailed execution times and nonlinear iteration counts summarized in Tables~\ref{tab:perf_T1} to~\ref{tab:perf_T5}.

Across all examined cases, the proposed JSNK-NLE-EL scheme achieves a remarkable 106.6$\times$ to 123.0$\times$ speed-up compared to the rigorous JSNK-NLE scheme. In the JSNK-NLE scheme, the primary computational burden is concentrated within the Jacobian evaluation, specifically inside the complex multi-batch pebble temperature evaluations. By substituting these with the homogenized low-order surrogate, the NLE-EL framework substantially overcomes this bottleneck, requiring about 40\% of the Jacobian evaluation time. Crucially, the homogenized low-order surrogate does not significantly degrade solver convergence. The total Newton iteration count for NLE-EL exhibits no significant inflation relative to the NLE reference.

When compared with the JSNK-NLE-OS scheme, the NLE-EL scheme delivers a consistent speed-up factor ranging from 1.5 to 3.0. The most pronounced performance gain is observed in Case T4, where NLE-EL outperforms NLE-OS by a factor of 3.0 in terms of CPU time. This optimization peak is related to the numerical challenges introduced by the larger time step ($\Delta t = 5$\,s) adopted in Case T4. Under the larger time step, the physical state variables deviate drastically between successive time steps. The NLE-OS suffers from a degraded convergence rate, necessitating a substantial increase in nonlinear iterations to resolve the time step. In contrast, the NLE-EL scheme maintains tight Jacobian consistency, avoiding this iteration penalty.

In summary, the JSNK-NLE-EL scheme consistently demonstrates the lowest computational cost across all transient benchmarks. These results confirm the superior efficiency and algorithmic robustness of the EL-based JSNK framework for transient simulations.

\begin{table}[!htbp]
\centering
\caption{Comparison of computational performance and iteration counts for different NLE schemes (Case T1: Reactivity insertion transient)}
\label{tab:perf_T1}
\begin{tabular}{|c|c|c|c|}
\hline
& \textbf{NLE} & \textbf{NLE-OS} & \textbf{NLE-EL} \\
\hline
Total CPU Time (s) & 4140.70 & 56.67 & 33.67 \\
\hline
Jacobian Evaluation Time (s) & 3350.30 & 33.06 & 14.29 \\
\hline
Multi-batch Model Cost (s) & 4124.40 & 19.70 & 16.01 \\
\hline
Low-order Model Cost (s) & --- & --- & 2.34 \\
\hline
Averaged Newton Iterations & 6.17 & 8.01 & 6.41 \\
\hline
Speed-up & 1.00$\times$ & 73.07$\times$ & 123.0$\times$ \\
\hline
\end{tabular}
\end{table}

\begin{table}[!htbp]
\centering
\caption{Comparison of computational performance and iteration counts for different NLE schemes (Case T2: Inlet flow reduction transient)}
\label{tab:perf_T2}
\begin{tabular}{|c|c|c|c|}
\hline
& \textbf{NLE} & \textbf{NLE-OS} & \textbf{NLE-EL} \\
\hline
Total CPU Time (s) & 3903.60 & 69.14 & 36.63 \\
\hline
Jacobian Evaluation Time (s) & 3170.80 & 41.77 & 13.36 \\
\hline
Multi-batch Model Cost (s) & 3884.90 & 18.96 & 16.33 \\
\hline
Low-order Model Cost (s) & --- & --- & 2.17 \\
\hline
Averaged Newton Iterations & 5.62 & 7.09 & 5.83 \\
\hline
Speed-up & 1.00$\times$ & 56.46$\times$ & 106.6$\times$ \\
\hline
\end{tabular}
\end{table}

\begin{table}[!htbp]
\centering
\caption{Comparison of computational performance and iteration counts for different NLE schemes (Case T3: Standard power ramp transient)}
\label{tab:perf_T3}
\begin{tabular}{|c|c|c|c|}
\hline
& \textbf{NLE} & \textbf{NLE-OS} & \textbf{NLE-EL} \\
\hline
Total CPU Time (s) & 3782.10 & 57.65 & 34.63 \\
\hline
Jacobian Evaluation Time (s) & 3074.60 & 26.38 & 13.00 \\
\hline
Multi-batch Model Cost (s) & 3764.00 & 21.82 & 15.42 \\
\hline
Low-order Model Cost (s) & --- & --- & 2.12 \\
\hline
Averaged Newton Iterations & 5.64 & 8.69 & 5.64 \\
\hline
Speed-up & 1.00$\times$ & 65.60$\times$ & 109.2$\times$ \\
\hline
\end{tabular}
\end{table}

\begin{table}[!htbp]
\centering
\caption{Comparison of computational performance and iteration counts for different NLE schemes (Case T4: Power ramp transient with a large time step, $\Delta t = 5$\,s)}
\label{tab:perf_T4}
\begin{tabular}{|c|c|c|c|}
\hline
& \textbf{NLE} & \textbf{NLE-OS} & \textbf{NLE-EL} \\
\hline
Total CPU Time (s) & 1274.70 & 31.18 & 10.50 \\
\hline
Jacobian Evaluation Time (s) & 1108.00 & 20.80 & 4.71 \\
\hline
Multi-batch Model Cost (s) & 1268.10 & 6.80 & 4.14 \\
\hline
Low-order Model Cost (s) & --- & --- & 0.70 \\
\hline
Averaged Newton Iterations & 6.00 & 11.75 & 6.70 \\
\hline
Speed-up & 1.00$\times$ & 40.88$\times$ & 121.4$\times$ \\
\hline
\end{tabular}
\end{table}

\begin{table}[!htbp]
\centering
\caption{Comparison of computational performance and iteration counts for different NLE schemes (Case T5: 3D power ramp transient with azimuthally non-uniform power distribution)}
\label{tab:perf_T5}
\begin{tabular}{|c|c|c|c|}
\hline
& \textbf{NLE} & \textbf{NLE-OS} & \textbf{NLE-EL} \\
\hline
Total CPU Time (s) & 162688.21 & 2001.60 & 1355.70 \\
\hline
Jacobian Evaluation Time (s) & 153547.89 & 912.46 & 649.23 \\
\hline
Multi-batch Model Cost (s) & 162613.45 & 302.93 & 207.14 \\
\hline
Low-order Model Cost (s) & --- & --- & 61.55 \\
\hline
Averaged Newton Iterations & 4.88 & 7.70 & 5.01 \\
\hline
Speed-up & 1.00$\times$ & 81.26$\times$ & 120.0$\times$ \\
\hline
\end{tabular}
\end{table}

\FloatBarrier
\subsection{Sensitivity Analysis}
\label{sec:sensitivity}

To examine the robustness of the JSNK-NLE-EL scheme, this subsection reports three parametric studies: the sensitivity to the batch-power heterogeneity (i.e., the burnup distribution), to the fuel-pebble discretization (number of batches and radial layers), and to the time step. All runs use the same code version, inputs, and solver settings as the steady and transient benchmarks of the previous subsections, so every case here is directly comparable with Cases S1--S2 and T1--T5; the nominal heterogeneity level and the $(15,10)$ discretization coincide with the base steady Case S1.

\paragraph{Sensitivity to batch-power heterogeneity.}
The batch fission-power share $f_k$ was scaled around its nominal equilibrium distribution (batch volume fractions $p_k$ kept fixed, $\sum_k f_k=\sum_k p_k=1$) through $f'_k=p_k\,[1+\beta(r_k-1)]$, $\beta\in\{0,1,2\}$, plus an extreme fresh/irradiated two-point distribution, giving within-cell power-density spreads $q_{\max}/q_{\min}\approx 1\times$ (uniform), $2.7\times$ (nominal), $11.3\times$ (strong), and $19.5\times$ (extreme). Table~\ref{tab:sens_hetero} shows that equivalence to the rigorous NLE reference is preserved at every level: the NLE-EL and NLE $k_{\mathrm{eff}}$ agree to all twelve printed digits, i.e., to relative differences of order $10^{-12}$, and the maximum fuel-kernel temperature agrees to within $\le1.5\times10^{-10}$ relative.

\begin{table}[!htbp]
\centering
\caption{Steady-state equivalence of JSNK-NLE-EL versus rigorous JSNK-NLE under varying batch-power heterogeneity (Case S1).}
\label{tab:sens_hetero}
\begin{tabular}{|c|c|c|c|c|}
\hline
Heterogeneity & $k_{\mathrm{eff}}$ & rel.\ err.\ in $k_{\mathrm{eff}}$ & Fuel $T_{\max}$ (${}^{\circ}$C) & rel.\ err.\ in $T_{\max}$ \\
\hline
uniform ($\approx1\times$) & 0.983684568621 & $1.5\times10^{-12}$ & 937.53 & $7.3\times10^{-13}$ \\
\hline
nominal ($\approx2.7\times$) & 0.983756373581 & $2.7\times10^{-12}$ & 940.41 & $1.4\times10^{-12}$ \\
\hline
strong ($\approx11.3\times$) & 0.983824221095 & $3.1\times10^{-12}$ & 955.73 & $5.7\times10^{-12}$ \\
\hline
extreme ($\approx19.5\times$) & 0.983967179134 & $4.6\times10^{-12}$ & 1404.59 & $1.5\times10^{-10}$ \\
\hline
\end{tabular}
\end{table}

The computational cost is essentially unchanged across the heterogeneity levels, because $f_k$ redistributes only the fission-power split between batches and does not alter the problem size. Table~\ref{tab:sens_fkeff} lists the Newton counts and wall times of the three schemes over the four levels. The Newton counts are flat and scheme-dependent only --- NLE 5 and NLE-EL 7 (identical to Case S1), NLE-OS 21 --- and the wall time is flat as well. NLE-EL is $\approx55$--$60\times$ faster than NLE and $\approx2.9\times$ faster than NLE-OS at every level, consistent with the Case S1 speed-up reported in Table~\ref{tab:perf_S1}.

\begin{table}[!htbp]
\centering
\caption{Computational cost versus batch-power heterogeneity on steady Case S1.}
\label{tab:sens_fkeff}
\resizebox{\textwidth}{!}{%
\begin{tabular}{|c|c|c|c|c|c|}
\hline
$f_k$ level & Newton (NLE/EL/OS) & CPU (s) (NLE/EL/OS) & EL/NLE & EL/OS \\
\hline
uniform ($\approx1\times$) & 5/7/21 & 71.11/1.20/3.42 & 59.3$\times$ & 2.86$\times$ \\
\hline
nominal ($\approx2.7\times$) & 5/7/21 & 71.06/1.29/3.61 & 59.3$\times$ & 2.86$\times$ \\
\hline
strong ($\approx11.3\times$) & 5/7/21 & 71.79/1.20/3.46 & 59.6$\times$ & 2.87$\times$ \\
\hline
extreme ($\approx19.5\times$) & 5/7/21 & 71.16/1.20/3.44 & 59.5$\times$ & 2.87$\times$ \\
\hline
\end{tabular}}
\end{table}

\paragraph{Sensitivity to the number of pebble batches and radial layers.}
Table~\ref{tab:sens_nl} reports the computational cost of NLE and NLE-EL on the steady Case S1 as the number of pebble batches $N$ and radial layers $L$ is varied. The rigorous NLE cost grows approximately linearly with $N$ and super-linearly with $L$, because the multi-batch solve is repeated inside every Jacobian evaluation, whereas the NLE-EL cost rises only mildly and monotonically; its advantage over NLE therefore widens with the discretization ($\approx21\times$--$145\times$ over the configurations tested). Equivalence is preserved at every configuration: NLE and NLE-EL $k_{\mathrm{eff}}$ agree to all twelve printed digits, and $k_{\mathrm{eff}}$ and the maximum fuel temperature converge monotonically as $L$ increases.

\begin{table}[!htbp]
\centering
\caption{Computational cost versus pebble batch number $N$ and radial-layer number $L$ on steady Case S1.}
\label{tab:sens_nl}
\resizebox{\textwidth}{!}{%
\begin{tabular}{|c|c|c|c|c|c|c|}
\hline
$(N,L)$ & local dof & \begin{tabular}[c]{@{}c@{}}Newton\\(NLE/EL)\end{tabular} & \begin{tabular}[c]{@{}c@{}}CPU (s)\\(NLE/EL)\end{tabular} & EL/NLE & NLE $k_{\mathrm{eff}}$ & $|\Delta k_{\mathrm{eff}}|$ \\
\hline
(5,10) & 12\,000 & 5/7 & 23.57/1.01 & 23.3$\times$ & 0.983751764561 & $<10^{-12}$ \\
\hline
(10,10) & 24\,000 & 5/7 & 46.95/1.15 & 41.0$\times$ & 0.983755499503 & $<10^{-12}$ \\
\hline
(15,10) & 36\,000 & 5/7 & 71.06/1.29 & 55.1$\times$ & 0.983756373581 & $<10^{-12}$ \\
\hline
(15,5) & 18\,000 & 5/7 & 21.57/1.01 & 21.3$\times$ & 0.983755894381 & $<10^{-12}$ \\
\hline
(15,20) & 72\,000 & 5/7 & 341.63/2.35 & 145.4$\times$ & 0.983756442045 & $<10^{-12}$ \\
\hline
\end{tabular}}
\end{table}

\paragraph{Sensitivity to the time step.}
The power-ramp transient was recomputed with fixed, non-adaptive implicit Euler steps over $\Delta t\in\{0.1,0.25,0.5,1,2,5\}$ s (100 s total). The time-discretization error is measured as the $L_\infty$ deviation of the maximum fuel-kernel temperature from the $\Delta t=0.1$ s reference; it grows approximately linearly with $\Delta t$ (first order). Both the per-step Newton count and the wall time stay low and bounded as the step grows, i.e., the nonlinear-convergence cost is not degraded by the step size.

\begin{table}[!htbp]
\centering
\caption{Time-discretization convergence and solver cost of NLE-EL on the power-ramp transient.}
\label{tab:sens_dt}
\resizebox{\textwidth}{!}{%
\begin{tabular}{|c|c|c|c|c|c|c|}
\hline
$\Delta t$ (s) & steps & $T$ at 50 s (${}^{\circ}$C) & $T$ at 100 s (${}^{\circ}$C) & $L_\infty$ (${}^{\circ}$C) & \begin{tabular}[c]{@{}c@{}}Newton\\(mean/max)\end{tabular} & CPU (s) \\
\hline
0.1 & 1000 & 926.00 & 894.82 & --- (ref.) & 5.01/7 & 232.3 \\
\hline
0.25 & 400 & 926.00 & 894.82 & $1.0\times10^{-3}$ & 5.86/6 & 107.6 \\
\hline
0.5 & 200 & 926.00 & 894.81 & $2.0\times10^{-3}$ & 6.01/7 & 61.8 \\
\hline
1 & 100 & 926.00 & 894.81 & $5.0\times10^{-3}$ & 6.77/7 & 34.6 \\
\hline
2 & 50 & 926.00 & 894.81 & $1.1\times10^{-2}$ & 7.06/8 & 21.9 \\
\hline
5 & 20 & 925.99 & 894.78 & $3.7\times10^{-2}$ & 8.55/10 & 19.4 \\
\hline
\end{tabular}}
\end{table}

\FloatBarrier
\subsection{Cross-code Comparison with TINTE}
\label{sec:cross_code}

The TINTE code~\cite{Gerwin2009}, developed by the J\"{u}lich Research Centre in Germany, is a coupled neutronics and thermal-hydraulics transient analysis program specifically designed for HTGR. TINTE serves as one of the primary industry-standard safety analysis tools for HTGR licensing worldwide. In this section, the reactivity insert ramp transient (Case T1) is simulated to compare the JSNK-NLE-EL scheme with the TINTE code. The steady state is based on the base steady Case S1.

It should be noted that TINTE employs a decoupled operator-splitting approach for the transient neutronics and thermal-hydraulics coupling, which ignores the inner iterations entirely~\cite{Gerwin2010}. To maintain its numerical stability and ensure full convergence of TINTE, the time-step size is strictly limited to $\Delta t = 0.1$\,s in this test. For a consistent comparison, JSNK-NLE-EL also uses $\Delta t = 0.1$\,s here (the standalone T1 benchmark in Table~\ref{tab:cases} uses 1\,s). The convergence tolerance for TINTE code is set as following: EPSNI = $10^{-8}$; EPSNO = $10^{-8}$; EPSFT = $10^{-5}$; EPSBT = $10^{-5}$; EPSGT = $10^{-5}$.

The physical agreement and computational cost are summarized in Table~\ref{tab:cross_code}. The results show that JSNK matches TINTE very well: the maximum difference in the fuel kernel temperature is less than 0.01~$^\circ$C during the whole transient. TINTE takes 654.7~s while JSNK-NLE-EL takes 173.2~s, corresponding to a 3.78$\times$ speed-up in wall-clock time. Because the two codes differ in coupling strategy, convergence criteria, and implementation, this ratio is reported as an engineering-level indication of efficiency rather than a controlled code-to-code benchmark.

\begin{table}[!htbp]
\centering
\caption{Computational cost and physical agreement between JSNK-NLE-EL and TINTE for Case T1}
\label{tab:cross_code}
\begin{tabular}{|c|c|c|c|}
\hline
& \textbf{TINTE} & \textbf{JSNK-NLE-EL} & \textbf{Speed up} \\
\hline
Transient-state time cost (s) & 654.7 & 173.2 & 3.78$\times$ \\
\hline
\end{tabular}
\end{table}

These results carry two important implications. First, the near-identical fuel kernel temperature histories confirm that the proposed JSNK-NLE-EL framework captures the transient thermal response with accuracy comparable to the industry-standard TINTE code, despite employing fundamentally different coupling strategies. Second, with the same time step, the 3.78$\times$ speed-up reflects the algorithmic and implementation differences between the two codes and indicates a clear practical efficiency advantage of the fully-implicit NLE-EL framework; the comparison remains an engineering-level indication rather than a controlled code-to-code benchmark. The favorable accuracy and efficiency demonstrated here confirm that the JSNK-NLE-EL framework is a viable and practical engineering tool for HTGR transient safety analysis.

\begin{figure}[!htbp]
  \centering
  \includegraphics[width=150mm]{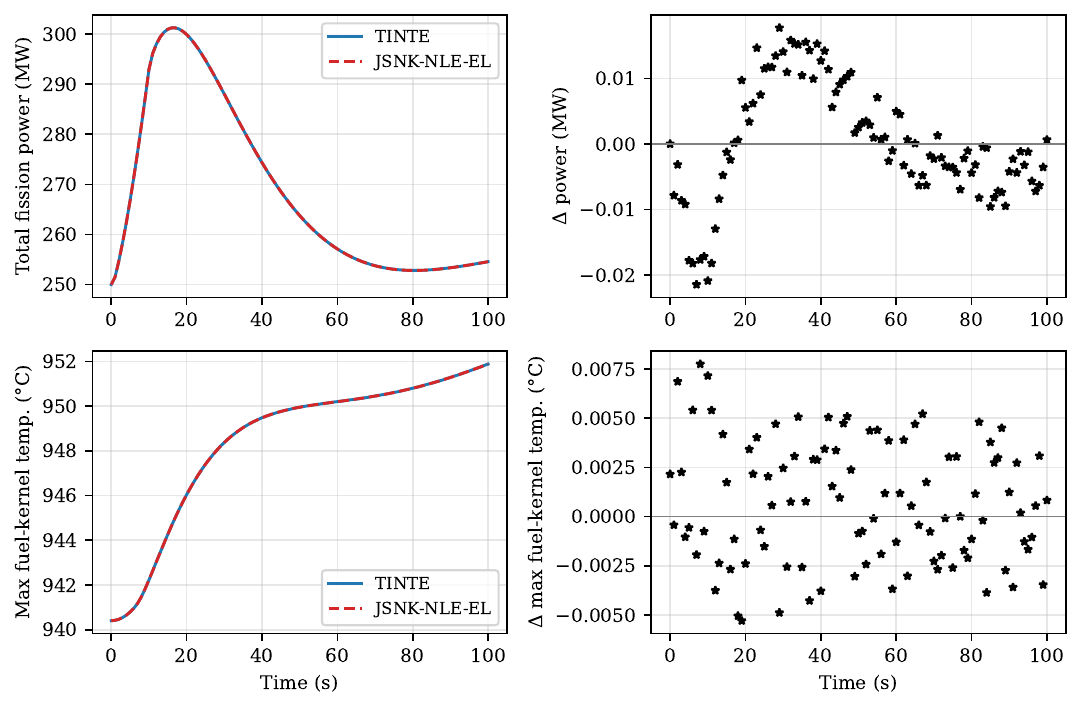}
  \caption{Cross-code comparison of the transient histories for Case T1: (a) total fission power and (c) maximum fuel-kernel temperature, with the corresponding differences in (b) and (d).}
  \label{fig:cross_code_histories}
\end{figure}

\begin{figure}[!hbtp]
    \centering
    \includegraphics[width=150mm]{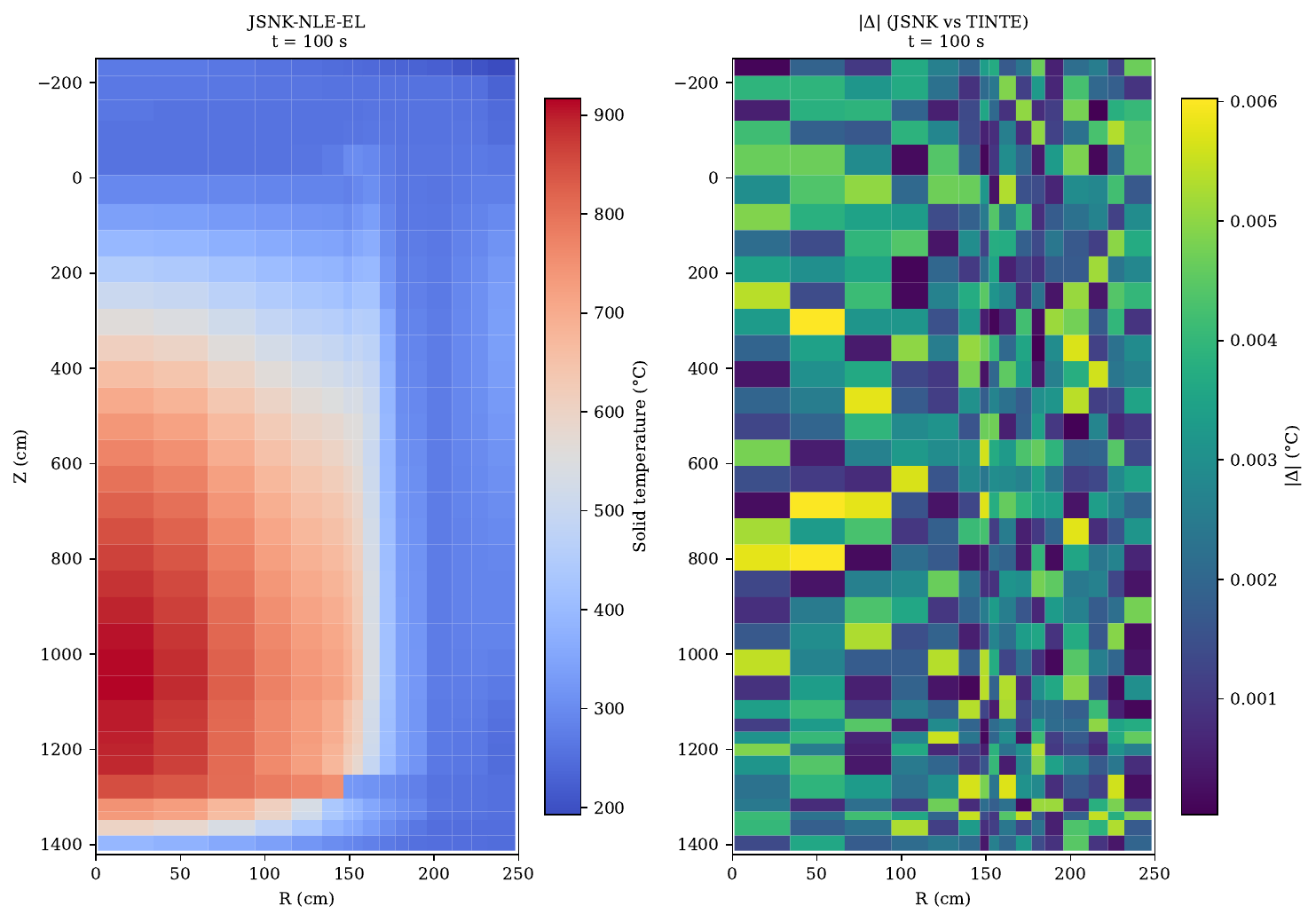}
    \caption{Macroscopic solid-temperature field of JSNK-NLE-EL at $t=100$ s (Case T1) and its absolute difference from TINTE.}
    \label{fig:cross_code_solid2d}
\end{figure}

In addition to the histories of Fig.~\ref{fig:cross_code_histories}, the transient agreement is confirmed spatially. Fig.~\ref{fig:cross_code_solid2d} compares the macroscopic solid-temperature field at the final state ($t=100$ s) over the core region; over the 341 core cells with $T>300\,^{\circ}$C the two codes agree cell-by-cell to within $0.006\,^{\circ}$C (maximum $0.0060$, mean $0.0026\,^{\circ}$C), consistent with the $<$0.01~$^{\circ}$C agreement reported above.

\FloatBarrier
\section{Conclusion}
\label{sec:conclusion}

In this study, a computationally efficient equivalent low-order nonlinear elimination (JSNK-NLE-EL) framework was developed and applied to the steady and transient multiphysics analysis of HTGRs. By substituting the expensive multi-batch pebble temperature evaluations with a homogenized low-order surrogate, the proposed methodology effectively eliminates the dominant computational bottleneck in Jacobian evaluations while keeping the Newton iteration counts comparable to those of the rigorous NLE scheme.

The JSNK-NLE-EL scheme was first rigorously verified under steady-state conditions (Cases S1--S2) against the reference solutions. The steady-state numerical results demonstrate that the NLE-EL scheme achieves excellent numerical agreement with the reference, with the relative errors of all key physical parameters, including fuel kernel temperature and gas temperature, remaining around $10^{-12}$. Crucially, the execution time of the proposed JSNK-NLE-EL scheme is reduced to approximately 1/60 of that required by the NLE scheme, and constitutes only about 1/3 of the computational cost of the NLE-OS scheme.

Based upon the steady-state verification, the transient numerical equivalence and efficiency of the JSNK-NLE-EL scheme were thoroughly evaluated across various standard operational and accidental transients (Cases T1--T5). The numerical results indicate that the maximum relative errors remain strictly bounded below $10^{-10}$ throughout the transient simulations. In terms of computational speed, the proposed JSNK-NLE-EL scheme achieves a 55 to 123 times speed-up compared to the standard JSNK-NLE scheme, while outperforming the JSNK-NLE-OS scheme by factors ranging from 1.5 to 3.0. Furthermore, cross-code validation against TINTE for a reactivity insertion transient shows excellent agreement, with a maximum peak fuel temperature difference less than 0.01~$^\circ$C and a 3.78$\times$ speed-up in wall-clock time.

Although the NLE-EL scheme is presented based on the JSNK framework in this study, it is equally applicable to other Newton--Krylov methods, including JFNK and DJNK. In future work, the comprehensive coupling of neutronic, thermal-hydraulic, multi-batch fuel pebble, and chemical (graphite corrosion) behaviors during HTGR water and air ingress accidents will be analyzed utilizing the NLE-EL scheme, thereby establishing an efficient, high-fidelity computational tool to further advance reactor safety analysis. Two related research directions will also be pursued: a full parallel scalability study of the framework, and a quantitative comparison with spatial-domain nonlinear preconditioners such as ASPIN and multiplicative Schwarz.

\noindent\textbf{DATA AVAILABILITY STATEMENT.} The data that support the findings of this study are available from the corresponding author upon reasonable request, subject to institutional approval.

\appendix
\titleformat{\section}{\bfseries}{}{0pt}{\MakeUppercase{#1}}
\hypersetup{bookmarksnumbered=false}
\section[APPENDIX A. Convergence Analysis of the NLE-EL Iteration]{APPENDIX A. Convergence Analysis of the NLE-EL Iteration}
\hypersetup{bookmarksnumbered=true}
\label{app:convergence}

This appendix provides the complete proof of the convergence statements summarized in Section~III.C.2. Throughout this appendix, $\|\cdot\|$ denotes an arbitrary fixed vector norm on $\mathbb{R}^{n}$ and, when applied to matrices, the corresponding induced matrix norm; all constants may depend on the chosen norm, and different norms are equivalent on the finite-dimensional space.

\noindent\textbf{Lemma A.1 (fixed point).} Suppose that $\hat{\mathbit{J}}(\mathbit{x}^{\ast})$ is invertible. Then $\mathbit{x}^{\ast}$ is a fixed point of the NLE-EL iteration if and only if $\mathbit{F}_{\mathrm{NLE}}(\mathbit{x}^{\ast})=\mathbit{0}$.

\noindent\textbf{Proof.} At a fixed point, $\mathbit{x}^{\ast}=\mathbit{x}^{\ast}-\hat{\mathbit{J}}(\mathbit{x}^{\ast})^{-1}\mathbit{F}_{\mathrm{NLE}}(\mathbit{x}^{\ast})$, which gives $\hat{\mathbit{J}}(\mathbit{x}^{\ast})^{-1}\mathbit{F}_{\mathrm{NLE}}(\mathbit{x}^{\ast})=\mathbit{0}$ and hence $\mathbit{F}_{\mathrm{NLE}}(\mathbit{x}^{\ast})=\mathbit{0}$. Conversely, if $\mathbit{F}_{\mathrm{NLE}}(\mathbit{x}^{\ast})=\mathbit{0}$, the update leaves $\mathbit{x}^{\ast}$ unchanged. $\square$

\noindent\textbf{Proposition A.2 (local convergence).} Assume that:
\begin{itemize}
\item[(i)] $\mathbit{F}_{\mathrm{NLE}}$ is continuously differentiable in a neighbourhood of $\mathbit{x}^{\ast}$, $\mathbit{F}_{\mathrm{NLE}}(\mathbit{x}^{\ast})=\mathbit{0}$, and $\mathbit{F}_{\mathrm{NLE}}'$ is Lipschitz continuous near $\mathbit{x}^{\ast}$ with constant $L$;
\item[(ii)] $\hat{\mathbit{J}}$ is continuous at $\mathbit{x}^{\ast}$ and $\hat{\mathbit{J}}_{\ast}\equiv\hat{\mathbit{J}}(\mathbit{x}^{\ast})$ is invertible.
\end{itemize}
Let $\mathbit{A}\equiv\mathbit{F}_{\mathrm{NLE}}'(\mathbit{x}^{\ast})$, $\hat{\mathbit{J}}_{\ast}\equiv\hat{\mathbit{J}}(\mathbit{x}^{\ast})$, $\mathbit{M}_{\ast}\equiv I-\hat{\mathbit{J}}_{\ast}^{-1}\mathbit{A}$, $\kappa\equiv\|\mathbit{M}_{\ast}\|$ (for the chosen norm), and $\rho_{\ast}\equiv\rho(\mathbit{M}_{\ast})$. If $\kappa<1$, then there exists $\delta>0$ such that, for every $\mathbit{x}^{(0)}$ with $\|\mathbit{x}^{(0)}-\mathbit{x}^{\ast}\|<\delta$, the NLE-EL iteration with exact linear solves converges linearly to $\mathbit{x}^{\ast}$; more precisely, for every $\kappa'\in(\kappa,1)$, $\delta$ can be chosen so that $\|\mathbit{x}^{(k+1)}-\mathbit{x}^{\ast}\|\le \kappa'\|\mathbit{x}^{(k)}-\mathbit{x}^{\ast}\|$ for all $k\ge0$. If, in addition, $\hat{\mathbit{J}}_{\ast}=\mathbit{A}$ and $\hat{\mathbit{J}}$ is Lipschitz continuous near $\mathbit{x}^{\ast}$, the convergence is quadratic.

If the linear systems are solved inexactly with residuals
\[
\mathbit{r}_k=\mathbit{F}_{\mathrm{NLE}}(\mathbit{x}^{(k)})+\hat{\mathbit{J}}(\mathbit{x}^{(k)})\,\delta\mathbit{x}^{(k)},\qquad \|\mathbit{r}_k\|\le\eta_k\|\mathbit{F}_{\mathrm{NLE}}(\mathbit{x}^{(k)})\|,
\]
then
\[
\|\mathbit{x}^{(k+1)}-\mathbit{x}^{\ast}\|\le (\kappa+C\eta_k+o(1))\|\mathbit{x}^{(k)}-\mathbit{x}^{\ast}\|.
\]
Local linear convergence follows if $\kappa<1$ and $\eta_k\le\eta_{\max}$ with $\kappa+C\eta_{\max}<1$. Superlinear or quadratic convergence requires $\kappa=0$ together with $\eta_k\to0$ or $\eta_k=O(\|\mathbit{F}_{\mathrm{NLE}}\|)$, respectively.

\noindent\textbf{Proof.} Let $e_k\equiv\mathbit{x}^{(k)}-\mathbit{x}^{\ast}$. By Taylor expansion and the $L$-Lipschitz continuity of $\mathbit{F}_{\mathrm{NLE}}'$,
\[
\mathbit{F}_{\mathrm{NLE}}(\mathbit{x}^{(k)})=\mathbit{A}e_k+\mathbit{R}_k,\qquad \|\mathbit{R}_k\|\le \frac{L}{2}\|e_k\|^2.
\]
For exact linear solves, $e_{k+1}=[I-\hat{\mathbit{J}}(\mathbit{x}^{(k)})^{-1}\mathbit{A}]e_k-\hat{\mathbit{J}}(\mathbit{x}^{(k)})^{-1}\mathbit{R}_k$. By continuity of $\hat{\mathbit{J}}$ at $\mathbit{x}^{\ast}$ and invertibility of $\hat{\mathbit{J}}_{\ast}$, for $\|e_k\|$ sufficiently small we have $\|I-\hat{\mathbit{J}}(\mathbit{x}^{(k)})^{-1}\mathbit{A}\|\le \kappa+\epsilon$ and $\|\hat{\mathbit{J}}(\mathbit{x}^{(k)})^{-1}\|\le M_{\mathrm{inv}}$. Choose $\epsilon>0$ with $\kappa+2\epsilon<1$, and choose $\delta>0$ small enough that $(LM_{\mathrm{inv}}/2)\delta\le\epsilon$; then
\[
\|e_{k+1}\|\le(\kappa+\epsilon)\|e_k\|+\frac{LM_{\mathrm{inv}}}{2}\|e_k\|^2\le(\kappa+2\epsilon)\|e_k\|.
\]
With $\kappa'=\kappa+2\epsilon<1$, induction gives $\|e_k\|\le(\kappa')^k\|e_0\|<\delta$ for all $k\ge0$, so the iterates remain in the neighbourhood and converge linearly. If $\hat{\mathbit{J}}_{\ast}=\mathbit{A}$, then $\kappa=0$; if $\hat{\mathbit{J}}$ is Lipschitz near $\mathbit{x}^{\ast}$, $\|I-\hat{\mathbit{J}}(\mathbit{x}^{(k)})^{-1}\mathbit{A}\|=O(\|e_k\|)$, giving $\|e_{k+1}\|=O(\|e_k\|^2)$.

For inexact linear solves, substituting $\delta\mathbit{x}^{(k)}=-\hat{\mathbit{J}}(\mathbit{x}^{(k)})^{-1}\mathbit{F}_{\mathrm{NLE}}(\mathbit{x}^{(k)})+\hat{\mathbit{J}}(\mathbit{x}^{(k)})^{-1}\mathbit{r}_k$ gives
\[
e_{k+1}=[I-\hat{\mathbit{J}}(\mathbit{x}^{(k)})^{-1}\mathbit{A}]e_k+\hat{\mathbit{J}}(\mathbit{x}^{(k)})^{-1}\mathbit{r}_k-\hat{\mathbit{J}}(\mathbit{x}^{(k)})^{-1}\mathbit{R}_k.
\]
Using $\|\mathbit{F}_{\mathrm{NLE}}(\mathbit{x}^{(k)})\|\le C_F\|e_k\|$ and $\|\mathbit{r}_k\|\le\eta_k\|\mathbit{F}_{\mathrm{NLE}}(\mathbit{x}^{(k)})\|$ yields $\|e_{k+1}\|\le(\kappa+C\eta_k+o(1))\|e_k\|$. The stated linear, superlinear, and quadratic conclusions then follow; the superlinear and quadratic statements are the standard inexact-Newton results~\cite{Dembo1982,Kelley2003}. $\square$

\noindent\textbf{Corollary A.3 (spectral-radius criterion).} Under assumptions (i)--(ii) of Proposition A.2, let $\mathbit{M}_{\ast}\equiv I-\hat{\mathbit{J}}_{\ast}^{-1}\mathbit{A}$ and $\rho_{\ast}\equiv\rho(\mathbit{M}_{\ast})$. If $\rho_{\ast}<1$, then there exists an invertible matrix $\mathbit{S}$ such that the weighted Euclidean norm $\|\mathbit{x}\|_W=\|\mathbit{S}\mathbit{x}\|_2$ satisfies
\[
\kappa_W\equiv\|\mathbit{S}\mathbit{M}_{\ast}\mathbit{S}^{-1}\|_2<1.
\]
Consequently, the local linear convergence conclusions of Proposition A.2 hold in the norm $\|\cdot\|_W$, and hence in every norm on $\mathbb{R}^{n}$.

\noindent\textbf{Proof.} By the standard spectral-radius norm equivalence, for any $\epsilon>0$ with $\rho_{\ast}+\epsilon<1$ there exists an invertible $\mathbit{S}$ such that $\|\mathbit{S}\mathbit{M}_{\ast}\mathbit{S}^{-1}\|_2\le\rho_{\ast}+\epsilon<1$ (e.g., from the Schur form with diagonal scaling). Since $\|\cdot\|_W$ is equivalent to the original norm, Proposition A.2 applies in $\|\cdot\|_W$; norm equivalence then gives convergence in any norm. $\square$

\noindent\textbf{Corollary A.4 (homogeneous limit).} Suppose that all fuel-pebble batches are identical, their power fractions satisfy $f_k=p_k$, the thermophysical properties are constant, and the net inter-batch radiative exchange vanishes. Then the exact multi-batch pebble mapping coincides with the low-order mapping, $\mathbit{g}(\mathbit{x})=\bar{\mathbit{g}}(\mathbit{x})$ in a neighbourhood of the solution, so that $\mathbit{\delta}_{\mathrm{LO}}=\mathbit{0}$ and $\hat{\mathbit{J}}(\mathbit{x}^{\ast})=\mathbit{A}$. Consequently $\kappa=0$ and $\rho_{\ast}=0$, and under the assumptions of Proposition A.2 the convergence is locally quadratic.

\noindent\textbf{Proof.} Under these assumptions the $N$ batch equations reduce to $N$ identical single-batch equations. With $f_k=p_k$, constant properties, and vanishing net inter-batch radiation, these coincide with the low-order equation with averaged properties; hence $\mathbit{g}=\bar{\mathbit{g}}$ near $\mathbit{x}^{\ast}$, so $\mathbit{\delta}_{\mathrm{LO}}=\mathbit{0}$ and $\hat{\mathbit{J}}_{\ast}=\mathbit{A}$. Thus $\kappa=\rho_{\ast}=0$, and Proposition A.2 gives local quadratic convergence when $\hat{\mathbit{J}}$ is Lipschitz near $\mathbit{x}^{\ast}$. $\square$

\noindent\textbf{Remark A.5 (general heterogeneous case).} In general, $\hat{\mathbit{J}}_{\ast}-\mathbit{A}=-(\partial\mathbit{F}/\partial\mathbit{g})(\partial\mathbit{\delta}_{\mathrm{LO}}/\partial\mathbit{x})$ is nonzero when the batches differ in burnup, power, or properties, or when the inter-batch radiative coupling and temperature-dependent properties are not reproduced by the low-order Jacobian. Hence $\rho_{\ast}>0$ in general, and $\rho_{\ast}<1$ (equivalently, the existence of a norm in which $\kappa<1$) is a local contraction assumption rather than a proved consequence of the low-order model; only the linear estimate of Proposition A.2 is then guaranteed. The numerical estimate reported below provides support for this local contraction assumption in the tested case, but it is not a substitute for a general proof.

\medskip
\noindent\textbf{Numerical verification of the contraction condition.}
To illustrate the criterion above, $\mathbit{A}$ and $\hat{\mathbit{J}}_{\ast}$ were evaluated numerically at the same converged state $\mathbit{x}^{\ast}$ of the 2D T3 power-ramp transient ($\Delta t=1$ s) at $t=50$ s for both the nominal batch-power heterogeneity ($q_{\max}/q_{\min}\approx2.7$) and the extreme heterogeneity ($q_{\max}/q_{\min}\approx19.5$). At this state the complete Jacobians (including the dense row of the power constraint) satisfy $\|\mathbit{J}_{\mathrm{EL}}-\mathbit{J}_{\mathrm{NLE}}\|_F/\|\mathbit{J}_{\mathrm{NLE}}\|_F=1.60\times10^{-6}$ (nominal) and $1.61\times10^{-6}$ (extreme), and the converged solutions of the two schemes agree to $\|\mathbit{x}_{\mathrm{EL}}-\mathbit{x}_{\mathrm{NLE}}\|_2/\|\mathbit{x}_{\mathrm{NLE}}\|_2=1.82\times10^{-12}$ and $2.82\times10^{-11}$, respectively.

For the weighted norm, let $\mathbit{S}=\operatorname{diag}(1/s_1,\ldots,1/s_n)$, where $s_j=s_f$ for all unknowns belonging to physical field $f$ and $s_f$ is the root-mean-square value of $|x_j^{\ast}|$ over that field. The field groups are $\Phi_1$, $\Phi_2$, $k_{\mathrm{eff}}$, $T_s$, $P_f$, $V_x$, $V_y$, and $T_f$, with nominal-case RMS values $2.68$, $2.77$, $0.986$, $306.7$, $6.92\times10^{4}$, $10.75$, $18.49$, and $511.1$, respectively; the extreme-case RMS values differ from these by less than $0.1\%$. Defining the weighted Euclidean norm $\|\mathbit{x}\|_W=\|\mathbit{S}\mathbit{x}\|_2$, the corresponding contraction factor is
\[
\kappa_W\equiv\|\mathbit{S}\mathbit{M}_{\ast}\mathbit{S}^{-1}\|_2=\left\|I-\mathbit{S}\hat{\mathbit{J}}_{\ast}^{-1}\mathbit{A}\mathbit{S}^{-1}\right\|_2 .
\]
Numerical evaluation gives $\rho_{\ast}=3.48\times10^{-3}$ (nominal) and $3.49\times10^{-3}$ (extreme), both less than $1$ (all eigenvalues of $\mathbit{M}_{\ast}$ satisfy $|\lambda|\le3.49\times10^{-3}$), and $\kappa_W=8.63\times10^{-3}$ (nominal) and $8.01\times10^{-3}$ (extreme), both less than $1$, as summarized in Table~\ref{tab:q_verification}. Within this time step, both schemes converge in five Newton iterations in the nominal case (terminal residual norms $5.70\times10^{-7}$ and $8.64\times10^{-7}$ in the $L_2$ norm for NLE and NLE-EL, respectively), and in five and six iterations in the extreme case (terminal residual norms $6.52\times10^{-7}$ and $4.37\times10^{-8}$, respectively). These values are consistent with the local contraction estimate and with the comparable iteration counts of NLE-EL and NLE.

\begin{table}[!htbp]
\centering
\caption{Numerical verification of the contraction condition at the converged state of Case T3 (2D power ramp, $\Delta t=1$ s, $t=50$ s) for nominal ($q_{\max}/q_{\min}\approx2.7$) and extreme ($\approx19.5$) batch-power heterogeneity.}
\label{tab:q_verification}
\begin{tabular}{|l|c|c|}
\hline
Quantity & Nominal & Extreme \\
\hline
$\|\mathbit{x}_{\mathrm{EL}}-\mathbit{x}_{\mathrm{NLE}}\|_2/\|\mathbit{x}_{\mathrm{NLE}}\|_2$ & $1.82\times10^{-12}$ & $2.82\times10^{-11}$ \\
$\rho_{\ast}=\rho(\mathbit{M}_{\ast})$ & $3.48\times10^{-3}$ & $3.49\times10^{-3}$ \\
$\kappa_W=\|\mathbit{S}\mathbit{M}_{\ast}\mathbit{S}^{-1}\|_2$ & $8.63\times10^{-3}$ & $8.01\times10^{-3}$ \\
Newton iterations (NLE / NLE-EL) & 5 / 5 & 5 / 6 \\
\hline
\end{tabular}
\end{table}

\section*{Nomenclature}

\subsubsection*{Subscripts and Superscripts}
\noindent\begin{tabular}{@{}p{0.18\linewidth} p{0.76\linewidth}@{}}
$\mathrm{adj}$ & Adjacent mesh parameters \\
$b$ & Fuel pebble (batch-level) parameters \\
$\mathrm{fue}$ & Fuel kernel parameters \\
$g$ & Macroscopic gas (coolant) field parameters \\
$g$, $g'$ & Neutron group indexes \\
$i$ & Delayed neutron precursors group indexes \\
$k$, $m$ & Multi-batch fuel pebble indexes \\
$\mathrm{mac}$ & Macroscopic mesh parameters \\
$\mathrm{mod}$ & Moderator parameters \\
$\mathrm{neut}$ & Neutronic field parameters \\
$\mathrm{peb}$ & Pebble parameters \\
$s$ & Macroscopic solid field parameters \\
$\mathrm{ther}$ & Thermal-hydraulic field parameters \\
\end{tabular}

\vspace{1em}
\subsubsection*{Greek Symbols}
\noindent\begin{tabular}{@{}p{0.18\linewidth} p{0.76\linewidth}@{}}
$\alpha$ & Heat transfer coefficient, $\mathrm{W}{\cdot}\mathrm{m}^{-3}{\cdot}\mathrm{K}^{-1}$ \\
$\beta$ & Fraction of delayed neutrons \\
$\epsilon$ & Emissivity \\
$\varepsilon$ & Porosity \\
$\lambda$ & Thermal conductivity, $\mathrm{W}{\cdot}\mathrm{m}^{-1}{\cdot}\mathrm{K}^{-1}$ \\
$\lambda_{\mathrm{eff},b}$ & Effective thermal conductivity of the pebble bed, $\mathrm{W}{\cdot}\mathrm{m}^{-1}{\cdot}\mathrm{K}^{-1}$ \\
$\lambda_i$ & Decay constant, $\mathrm{s}^{-1}$ \\
$\mu$ & Dynamic viscosity of the coolant, $\mathrm{Pa}{\cdot}\mathrm{s}$ \\
$\nu$ & Average number of neutrons emitted per fission \\
$\rho$ & Density, $\mathrm{kg}{\cdot}\mathrm{m}^{-3}$ \\
$\sigma$ & Stefan--Boltzmann constant, $\mathrm{W}{\cdot}\mathrm{m}^{-2}{\cdot}\mathrm{K}^{-4}$ \\
$\Sigma$ & Macro cross-section, $\mathrm{m}^{-1}$ \\
$\phi$ & Neutron scalar flux, $\mathrm{m}^{-2}{\cdot}\mathrm{s}^{-1}$ \\
$\chi$ & Fission spectrum \\
$\Omega$ & Coated particle overheating parameter, $\mathrm{K}{\cdot}\mathrm{m}^3{\cdot}\mathrm{W}^{-1}$ \\
\end{tabular}

\vspace{1em}
\subsubsection*{Latin Symbols}
\noindent\begin{tabular}{@{}p{0.18\linewidth} p{0.76\linewidth}@{}}
$C_i$ & Delayed neutron precursor concentration, $\mathrm{m}^{-3}$ \\
$c_p$ & Specific heat capacity, $\mathrm{J}{\cdot}\mathrm{kg}^{-1}{\cdot}\mathrm{K}^{-1}$ \\
$D$ & Diffusion coefficient, $\mathrm{m}$ \\
$D_h$ & Hydraulic diameter, $\mathrm{m}$ \\
$f_k$ & Fission power fraction of $k$-th batch \\
$g$ & Gravitational acceleration, $\mathrm{m}{\cdot}\mathrm{s}^{-2}$ \\
$G$ & Number of neutron groups \\
$G_{\mathrm{m}}$ & Local superficial mass flux of the coolant, $\mathrm{kg}{\cdot}\mathrm{m}^{-2}{\cdot}\mathrm{s}^{-1}$ \\
$K_{\mathrm{res}}$ & Coolant flow resistance coefficient, $\mathrm{Pa}{\cdot}\mathrm{s}{\cdot}\mathrm{m}^{-2}$ \\
$k_{\mathrm{eff}}$ & Effective multiplication factor \\
$k_t$ & Time-dependent fission-source factor (prescribed or solved with the total-power constraint) \\
$N$ & Total number of pebble batches \\
$p$ & Pressure, $\mathrm{Pa}$ \\
$p_k$ & Volume fraction of $k$-th batch \\
$P_{\mathrm{target}}$ & Prescribed total nuclear power, $\mathrm{W}$ \\
$Q_{\mathrm{nuc}}$ & Total nuclear power, $\mathrm{W}$ \\
$q$ & Heat source density, $\mathrm{W}{\cdot}\mathrm{m}^{-3}$ \\
$R$ & Pebble radius, $\mathrm{m}$ \\
$T$ & Temperature, $^\circ\mathrm{C}$ \\
$U, V, W$ & Radial, axial, azimuthal Darcy (superficial) velocity components, $\mathrm{m}{\cdot}\mathrm{s}^{-1}$ \\
$\mathbit{U}$ & Darcy (superficial) velocity vector, $\mathrm{m}{\cdot}\mathrm{s}^{-1}$ \\
$v$ & Neutron velocity, $\mathrm{m}{\cdot}\mathrm{s}^{-1}$ \\
$\Delta V$ & Mesh volume, $\mathrm{m}^3$ \\
\end{tabular}

\vspace{1em}
\subsubsection*{Abbreviations}
\noindent\begin{tabular}{@{}p{0.25\linewidth} p{0.69\linewidth}@{}}
DJNK & Finite Difference-based Jacobian Newton--Krylov \\
GMRES & Generalized Minimal Residual \\
JFNK & Jacobian-Free Newton--Krylov \\
JSNK & Jacobian-Split Newton--Krylov \\
JSNK-NLE & JSNK with standard Nonlinear Elimination \\
JSNK-NLE-EL & JSNK with Equivalent Low-order NLE \\
JSNK-NLE-OS & JSNK with Operator-Split NLE \\
MLE & Multi-Level Elimination \\
NK & Newton--Krylov \\
NLE & Nonlinear Elimination \\
\end{tabular}

\pagebreak
\section*{Acknowledgments}

This work was supported by the National Natural Science Foundation of China 12275150, National Key R\&D Program of China number 2022YFB1903000, Beijing Natural Science Foundation number 1212012, and Research Project of China National Nuclear Corporation.

\pagebreak
\bibliographystyle{style/ans_js}
\bibliography{bibliography}

@article{Koster2003,
	Author = {Koster, A. and Matzner, H. D. and Nicholsi, D. R.},
	Journal = {Nuclear Engineering and Design},
	Pages = {231--245},
	Title = {PBMR design for the future},
	Volume = {222},
	Year = {2003}}

@article{ZhongWu2002,
	Author = {Wu, Z. and Lin, D. and Zhong, D.},
	Journal = {Nuclear Engineering and Design},
	Pages = {25--32},
	Title = {The design features of the HTR-10},
	Volume = {218},
	Year = {2002},
	doi = {https://doi.org/10.1016/S0029-5493(02)00182-6}}

@article{Zhang2009,
	Author = {Zhang, Z. and Wu, Z. and Wang, D. and Xu, Y. and Sun, Y. and Li, F. and Dong, Y.},
	Journal = {Nuclear Engineering and Design},
	Pages = {1212--1219},
	Title = {Current status and technical description of Chinese 2$\times$250 MWth HTR-PM demonstration plant},
	Volume = {239},
	Year = {2009}}

@book{Kugeler2018,
	Author = {Kugeler, K. and Zhang, Z.},
	Publisher = {Springer Berlin, Heidelberg},
	Title = {Modular high-temperature gas-cooled reactor power plant},
	Year = {2018}}

@book{Kelley2003,
	Author = {Kelley, C. T.},
	Publisher = {SIAM},
	Title = {Solving nonlinear equations with Newton's method},
	Year = {2003}}

@article{Knoll2004,
	Author = {Knoll, D. A. and Keyes, D. E.},
	Journal = {Journal of Computational Physics},
	Pages = {357--397},
	Title = {Jacobian-free Newton--Krylov methods: a survey of approaches and applications},
	Volume = {193},
	Year = {2004},
	doi = {https://doi.org/10.1016/j.jcp.2003.08.010}}

@article{Liu2020,
	Author = {Liu, B. and Wu, Y. and Guo, J. and Zhang, H. and Niu, J. and Li, F.},
	Journal = {Annals of Nuclear Energy},
	Pages = {107670},
	Title = {Finite difference Jacobian based Newton-Krylov coupling method for solving multi-physics nonlinear system of nuclear reactor},
	Volume = {148},
	Year = {2020},
	doi = {https://doi.org/10.1016/j.anucene.2020.107670}}

@article{Liu2022DJNK,
	Author = {Liu, B. and Wu, Y. and Zhang, H. and Guo, J. and Li, F.},
	Journal = {Progress in Nuclear Energy},
	Pages = {104188},
	Title = {A Newton-Krylov method with dense row decomposition for steady-state neutronics/thermal-hydraulics problems},
	Volume = {147},
	Year = {2022},
	doi = {https://doi.org/10.1016/j.pnucene.2022.104188}}

@article{Liu2024,
	Author = {Liu, L. and Zhang, H. and Peng, X. and Dou, Q. and Wu, Y. and Guo, J. and Li, F.},
	Journal = {Nuclear Science and Engineering},
	Pages = {1911--1934},
	Title = {An Innovational Jacobian-Split Newton-Krylov Method Combining the Advantages of the Jacobian-Free Newton-Krylov Method and the Finite Difference Jacobian-Based Newton-Krylov Method},
	Volume = {198},
	Year = {2024},
	doi = {https://doi.org/10.1080/00295639.2023.2284447}}

@article{LiuJSNKnodate,
	Author = {Liu, L. and Zhang, H. and Wu, Y. and Guo, J. and Li, F.},
	Journal = {Annals of Nuclear Energy},
	Title = {Optimization of the Preconditioner for the JSNK Method in Solving Neutronic and Thermal-Hydraulic Coupling Problem in HTGR},
	Year = {n.d. (submitted)}}

@article{He2020,
	Author = {He, Q.},
	Journal = {Nuclear Engineering and Technology},
	Pages = {13},
	Title = {The JFNK method for the PWR's transient simulation considering neutronics, thermal hydraulics and mechanics},
	Volume = {52},
	Year = {2020}}

@article{Hu2017,
	Author = {Hu, L. and Chen, D. and Huang, Y. and Li, X. and Yuan, D. and Wang, Y.},
	Journal = {Applied Thermal Engineering},
	Pages = {610--622},
	Title = {JFNK method with a physics-based preconditioner for the fully implicit solution of one-dimensional drift-flux model in boiling two-phase flow},
	Volume = {116},
	Year = {2017},
	doi = {https://doi.org/10.1016/j.applthermaleng.2017.01.087}}

@phdthesis{Liu2022thesis,
	Author = {Liu, B.},
	School = {Tsinghua University},
	Title = {Research on DJNK Coupling Method for HTGR system},
	Year = {2022},
	Address = {Beijing}}

@article{LixunLiu2022,
	Author = {Liu, Lixun and Wu, Y. and Liu, B. and Zhang, H. and Guo, J. and Li, F.},
	Journal = {Annals of Nuclear Energy},
	Pages = {108823},
	Title = {A modified JFNK method for solving the fundamental eigenmode in k-eigenvalue problem},
	Volume = {167},
	Year = {2022}}

@article{Liu2023,
	Author = {Liu, L. and Zhang, H. and Wu, Y. and Liu, B. and Guo, J. and Li, F.},
	Journal = {Nuclear Engineering and Technology},
	Pages = {310--323},
	Title = {A modified JFNK with line search method for solving k-eigenvalue neutronics problems with thermal-hydraulics feedback},
	Volume = {55},
	Year = {2023},
	doi = {https://doi.org/10.1016/j.net.2022.09.009}}

@article{Tang2025,
	Author = {Tang, H. and Zhang, H. and Liu, L. and Peng, X. and Wu, Y. and Guo, J. and Li, F.},
	Journal = {Nuclear Science and Engineering},
	Pages = {1--24},
	Title = {Bounded Newton--Krylov Method for Chemistry-Flow--Heat Transfer Coupling Problem in High Temperature Gas-Cooled Reactors},
	Year = {2025}}

@article{Wu2022,
	Author = {Wu, Y. and Liu, B. and Zhang, H. and Guo, J. and Li, F.},
	Journal = {Annals of Nuclear Energy},
	Pages = {109281},
	Title = {A multi-level nonlinear elimination-based JFNK method for multi-scale multi-physics coupling problem in pebble-bed HTR},
	Volume = {176},
	Year = {2022},
	doi = {https://doi.org/10.1016/j.anucene.2022.109281}}

@article{Zhang2019,
	Author = {Zhang, H. and Guo, J. and Lu, J. and Niu, J. and Li, F. and Xu, Y.},
	Journal = {Annals of Nuclear Energy},
	Pages = {357--368},
	Title = {The comparison between nonlinear and linear preconditioning JFNK method for transient neutronics/thermal-hydraulics coupling problem},
	Volume = {132},
	Year = {2019},
	doi = {https://doi.org/10.1016/j.anucene.2019.04.053}}

@article{Cai2011,
	Author = {Cai, X.-C. and Li, X.},
	Journal = {SIAM Journal on Scientific Computing},
	Pages = {746--762},
	Title = {Inexact Newton methods with restricted additive Schwarz based nonlinear elimination for problems with high local nonlinearity},
	Volume = {33},
	Year = {2011}}

@article{Gong2019,
	Author = {Gong, S. and Cai, X.-C.},
	Journal = {SIAM Journal on Scientific Computing},
	Pages = {S390--S408},
	Title = {A nonlinear elimination preconditioned inexact Newton method for heterogeneous hyperelasticity},
	Volume = {41},
	Year = {2019}}

@article{LuluLiu2022,
	Author = {Liu, Lulu and Hwang, F.-N. and Luo, L. and Cai, X.-C. and Keyes, D. E.},
	Journal = {SIAM Journal on Scientific Computing},
	Pages = {A1579--A1605},
	Title = {A nonlinear elimination preconditioned inexact Newton algorithm},
	Volume = {44},
	Year = {2022}}

@article{Zhang2018,
	Author = {Zhang, H. and Guo, J. and Li, F. and Xu, Y. and Downar, T. J.},
	Journal = {Annals of Nuclear Energy},
	Pages = {301--310},
	Title = {Efficient simultaneous solution of multi-physics multi-scale nonlinear coupled system in HTR reactor based on nonlinear elimination method},
	Volume = {114},
	Year = {2018},
	doi = {https://doi.org/10.1016/j.anucene.2017.12.014}}

@techreport{Rutten2005,
	Author = {R{\"u}tten, H. J. and Haas, K. A. and Brockmann, H. and Scherer, W.},
	Institution = {Forschungszentrum J{\"u}lich},
	Title = {VSOP (99/05) computer code system},
	Year = {2005}}

@article{Zehner1970,
	Author = {Zehner, P. and Schl{\"u}nder, E. U.},
	Journal = {Chemie Ingenieur Technik},
	Pages = {933--941},
	Title = {W{\"a}rmeleitf{\"a}higkeit von Sch{\"u}ttungen bei m{\"a}{\ss}igen Temperaturen},
	Volume = {42},
	Year = {1970},
	doi = {https://doi.org/10.1002/cite.330421408}}

@article{Zhang2026,
	Author = {Zhang, H. and She, D. and Shi, L.},
	Journal = {Progress in Nuclear Energy},
	Pages = {106055},
	Title = {A rigorous method for multi-scale coupling of pebble bed and fuel pebble in high temperature gas-cooled reactor},
	Volume = {191},
	Year = {2026},
	doi = {https://doi.org/10.1016/j.pnucene.2025.106055}}

@techreport{Gerwin2010,
	Author = {Gerwin, H. and Scherer, W. and Lauer, A. and Clifford, I.},
	Institution = {Forschungszentrum J{\"u}lich GmbH Zentralbibliothek, Verlag},
	Title = {TINTE - nuclear calculation theory description report},
	Year = {2010},
	Address = {J{\"u}lich}}

@techreport{Gerwin2009,
	Author = {Gerwin, H. and Scherer, W. and Lauer, A. and Strydom, G.},
	Institution = {Forschungszentrum J{\"u}lich GmbH Zentralbibliothek, Verlag},
	Title = {TINTE - A two-dimensional code for reactor dynamics},
	Year = {2009},
	Address = {J{\"u}lich}}

@article{Bozdag2010,
	Author = {Bozda{\u{g}}, D. and {\c{C}}ataly{\"u}rek, {\"U}. V. and Gebremedhin, A. H. and Manne, F. and Boman, E. G. and {\"O}zg{\"u}ner, F.},
	Journal = {SIAM Journal on Scientific Computing},
	Pages = {2418--2446},
	Title = {Distributed-Memory Parallel Algorithms for Distance-2 Coloring and Related Problems in Derivative Computation},
	Volume = {32},
	Year = {2010},
	doi = {https://doi.org/10.1137/080732158}}

@article{Coleman1983,
	Author = {Coleman, T. F. and Mor{\'e}, J. J.},
	Journal = {SIAM Journal on Numerical Analysis},
	Pages = {187--209},
	Title = {Estimation of Sparse Jacobian Matrices and Graph Coloring Problems},
	Volume = {20},
	Year = {1983},
	doi = {https://doi.org/10.1137/0720013}}

@article{Liu2025,
	Author = {Liu, L. and Zhang, H. and Peng, X. and Dou, Q. and Wu, Y. and Guo, J. and Li, F.},
	Journal = {Nuclear Science and Engineering},
	Pages = {61--81},
	Title = {A Parallel Coloring Newton-Krylov Method for Multiphysics Coupling System in Nuclear Reactors},
	Volume = {199},
	Year = {2025},
	doi = {https://doi.org/10.1080/00295639.2024.2344956}}

@article{Zhang2024,
	Author = {Zhang, Z. and Dong, Y. and Li, F. and Huang, X. and Zheng, Y. and Dong, Z. and Zhang, H. and Chen, Z. and Li, X.},
	Journal = {Joule},
	Pages = {2146--2159},
	Title = {Loss-of-cooling tests to verify inherent safety feature in the world's first HTR-PM nuclear power plant},
	Volume = {8},
	Year = {2024}}

@article{Park2010,
	Author = {Park, H. and Knoll, D. A. and Gaston, D. and Martineau, R. C.},
	Journal = {Nuclear Science and Engineering},
	Pages = {118--133},
	Title = {Tightly Coupled Multiphysics Algorithms for Pebble Bed Reactors},
	Volume = {166},
	Year = {2010},
	doi = {https://doi.org/10.13182/NSE09-104}}

@article{Dembo1982,
	Author = {Dembo, Ron S. and Eisenstat, Stanley C. and Steihaug, Trond},
	Journal = {SIAM Journal on Numerical Analysis},
	Pages = {400--408},
	Title = {Inexact Newton Methods},
	Volume = {19},
	Number = {2},
	Year = {1982},
	doi = {https://doi.org/10.1137/0719025}}

\end{document}